\documentclass[11pt,aps,pra,onecolumn]{revtex4-2}
\usepackage{graphicx}
\graphicspath{{pics/}{images/}}
\usepackage{bm}
\usepackage{enumitem}
\usepackage{physics}
\usepackage{amssymb}
\usepackage{microtype}
\usepackage[hidelinks,bookmarks=false]{hyperref}

\newcommand{\dif}{\mathrm{d}}

\hypersetup{
    colorlinks=true,
    linkcolor=blue,
    citecolor=blue,
    urlcolor=blue,
    pdftitle={Relativistic Kinetic Theory in Plane-Wave Backgrounds},
    pdfauthor={S. Shekhanov, Z. Chen, C. Ridgers, S. V. Bulanov}
}

\begin{document}

\title{Relativistic Kinetic Theory in Plane-Wave Backgrounds}

\author{S.~Shekhanov}
\email{sviatoslav.shekhanov@york.ac.uk}
\affiliation{York Plasma Institute, University of York, York, United Kingdom}

\author{Z.~Chen}
\affiliation{York Plasma Institute, University of York, York, United Kingdom}

\author{C.~Ridgers}
\affiliation{York Plasma Institute, University of York, York, United Kingdom}

\author{S.~V.~Bulanov}
\affiliation{Extreme Light Infrastructure ERIC, ELI Beamlines Facility, Za Radnicí 835, 25241 Dolní Břežany, Czech Republic}

\begin{abstract}
We formulate a covariant light-front kinetic theory for relativistic electron ensembles interacting with strong plane-wave laser backgrounds. This plane-wave idealization neglects strong spatial focusing, standing-wave geometries, and self-consistent collective fields, which would break exact integrability across null phase hypersurfaces. It applies directly to ultrarelativistic electron beams whose transverse size and interaction length are small compared to the laser focal waist and Rayleigh range. By measuring invariant worldline flux across null phase hypersurfaces $\Sigma_\phi = \{x^\mu \mid k \cdot x = \phi\}$, spatial degrees of freedom integrate out cleanly without assuming spatial homogeneity. This construction defines the flux-weighted reduced distribution functions $g_\perp(r, \mathbf{p}_\perp, \phi) \equiv \bar{f}(\phi, r, \mathbf{p}_\perp)/r$, which is three-dimensional in momentum space for general polarization and reduces to two dimensions for linear polarization, together with the decoupled one-dimensional longitudinal distribution $g(r, \phi) \equiv \int \dif^2 p_\perp\, g_\perp$, where $r = k \cdot p$. Under a collinear photon emission kernel in the local constant field approximation (LCFA), we derive exact integro-differential kinetic equations for $g_\perp$ and $g$ and exploit the duality between the forward operator $\mathcal{L}_\phi^+$ and backward observable generator $\mathcal{L}_\phi$ to obtain exact evolution identities for the mean four-momentum, covariance tensor, and arbitrary joint moments. Within this operator framework, classical Landau--Lifshitz drift, order-matched Fokker--Planck diffusion, ultrarelativistic laboratory-time energy moments, and an analytically closed lower-triangular hierarchy in $x = r^{1/3}$ at $\chi \gg 1$ emerge as controlled limits. Applying $\mathcal{L}_\phi$ to central moments further proves that radiation reaction breaks Gaussian symmetry immediately, with skewness reversing from negative at onset to positive at late times and causing Gaussian and narrow-beam closures to fail; a four-moment maximum-entropy closure retaining the coupling between skewness and kurtosis reduces late-time energy-spread errors from $15.2\%$ to $0.6\%$. Finally, transforming to canonical transverse momentum casts the evolution as a pure jump system integrated deterministically via sparse matrix exponentials, providing a reference benchmark for 3D QED Particle-In-Cell simulations.
\end{abstract}

\maketitle

\newpage

\section{Introduction}
\label{sec:intro}

The interaction of ultra-intense laser pulses with high-energy electron beams represents a major frontier in modern plasma physics, high-energy astrophysics, and strong-field quantum electrodynamics (QED) \cite{DiPiazza2012,MarklundShukla2006,Gonoskov2022,Fedotov2023,Narozhny2015,Ritus1985}. With the development of multi-petawatt laser facilities, increasingly extreme electromagnetic-field regimes are becoming experimentally accessible---both in compact all-optical setups colliding intense lasers with laser-wakefield-accelerated (LWFA) electron beams \cite{Cole2018,Poder2018} and in high-precision, high-energy conventional-accelerator experiments such as LUXE \cite{Abramowicz2021}. These conditions enable the investigation of non-perturbative QED effects, electron-positron pair-production cascades \cite{BellKirk2008,Elkina2011,Ridgers2014,Bulanov2010}, and stochastic quantum radiation reaction, which can fundamentally alter electron-beam dynamics \cite{DiPiazza2008,Blackburn2020,Niel2018,Ridgers2017,NeitzDiPiazza2013,NeitzDiPiazza2014,Vranic2016,Bulanov2024}.

In classical electrodynamics, continuous radiation losses from accelerated charges are described by the Landau--Lifshitz (LL) equation \cite{LandauLifshitz,DiPiazza2008}. However, when the electron quantum parameter
\[
\chi=\frac{|e|}{m^3}\sqrt{-(F^{\mu\nu}p_\nu)^2}
\]
approaches unity, quantum recoil becomes significant and individual photon emissions can produce substantial changes in the electron momentum. In this regime, radiation reaction acquires an intrinsically stochastic character: electrons emit discrete high-energy photons according to quantum transition probabilities \cite{BaierKatkov1998,SokolovTernov1986,IldertonTorgrimsson2013,Torgrimsson2021,Torgrimsson2024}. The resulting stochastic recoil can broaden the electron energy distribution and induce pronounced spectral asymmetry \cite{NeitzDiPiazza2013,Vranic2016,Niel2018,Ridgers2017,Bulanov2024}.

Relativistic kinetic theory and Particle-In-Cell (PIC) simulations incorporating quantum electrodynamics through Monte Carlo emission algorithms have become standard tools for modelling these interactions \cite{Elkina2011,Ridgers2014,Gonoskov2015,Vranic2016}. While these approaches capture discrete photon emission, Monte Carlo implementations introduce statistical sampling noise, and commonly used tabulated emission rates can introduce additional interpolation errors. On the other hand, reduced analytical descriptions often rely on moment equations and prescribed distribution shapes, such as Gaussian or narrow-beam approximations \cite{Ridgers2017,Niel2018}. Previous studies have demonstrated that stochastic photon emission affects the evolution of the electron energy distribution beyond its mean energy and variance: higher-order moments become important for describing spectral deformation, while capturing them accurately generally requires retaining the full kinetic description \cite{NeitzDiPiazza2013,Vranic2016,Niel2018,Bulanov2024}.

To analyze these dynamics systematically, we formulate a light-front kinetic framework within a standard strong-field QED model: the electromagnetic background is a prescribed plane wave with wavevector $k^\mu = \omega(1,1,0,0)$, self-consistent mean fields and electron-positron pair production are neglected, and, when evaluating explicit transport and moment equations, photon emission is governed by spin-averaged rates in the local constant field approximation (LCFA) with collinear recoil. This plane-wave idealization models the interaction locally in the paraxial regime, where the transverse size of the electron bunch is small compared to the laser spot size and its propagation distance within the interaction region is short compared to the Rayleigh length. In more general non-planar fields, such as tightly focused laser pulses, counter-propagating standing waves, or self-consistent plasma fields, the explicit spatial dependence of the electromagnetic field tensor $F^{\mu\nu}(x)$ along the null phase hypersurfaces $\Sigma_\phi$ prevents it from being factored out of hypersurface integration. Consequently, the resulting transport equations retain explicit spatial dependence, while the breakdown of the plane-wave condition $k_\mu F^{\mu\nu}=0$ introduces additional couplings between longitudinal light-front momentum evolution and spatial field gradients.

Within this model, the resulting 1D and 3D light-front transport equations generalize the phase-evolution kinetic formulations of Neitz and Di Piazza \cite{NeitzDiPiazza2013,NeitzDiPiazza2014}, while their diffusive and energy-moment reductions connect directly to Niel et al.\ \cite{Niel2018} and Ridgers et al.\ \cite{Ridgers2017}. Rather than starting phenomenologically from a spatially integrated kinetic equation, however, we construct the formulation from invariant worldline counting across null hypersurfaces $\Sigma_\phi$ of constant laser phase $\phi = k \cdot x$. Retaining this full derivation serves three concrete purposes: (i) integrating over $\Sigma_\phi$ eliminates spatial degrees of freedom for localized or inhomogeneous bunches without imposing spatial homogeneity, provided boundary fluxes vanish; (ii) it defines the flux-weighted reduced distributions
\[
g_\perp(r,\mathbf{p}_\perp,\phi)\equiv\frac{\bar{f}(\phi,r,\mathbf{p}_\perp)}{r},
\qquad
g(r,\phi)\equiv\int \dif^2p_\perp\,g_\perp,
\]
where $r \equiv k \cdot p = \omega(p^0 - p^x)$ is the light-front longitudinal momentum, and supplies the natural counting measure under which the forward kinetic operator $\mathcal{L}_\phi^+$ and backward observable generator $\mathcal{L}_\phi$ are formal adjoints; and (iii) preserving the full 3D $(r,\mathbf{p}_\perp)$ structure of $g_\perp$ enables both covariant four-momentum tensor transport and direct 3D phase-space benchmarking against 3D QED PIC simulations.

Building on this foundation, the main contributions of this work are fourfold. First, we exploit the duality between $\mathcal{L}_\phi^+$ and the backward phase-evolution operator $\mathcal{L}_\phi$ to establish closed-form evolution identities for arbitrary ensemble observables without assuming a distribution shape. Applying $\mathcal{L}_\phi$ yields covariant transport identities for the mean four-momentum, the four-momentum covariance tensor $\Sigma^{\mu\nu}$, and arbitrary joint light-front moments. Although the nonlinear $\chi$-dependence of the emission kernel leaves finite-order polynomial hierarchies unclosed in general, this single operator framework systematically recovers classical LL friction \cite{DiPiazza2008}, order-matched Kramers--Moyal Fokker--Planck diffusion \cite{Niel2018}, and ultrarelativistic laboratory-time energy moments \cite{Ridgers2017} as controlled limits. Because discrete photon emissions induce instantaneous momentum recoils, the underlying stochastic dynamics forms a continuous-time Markov jump process. In the weak-recoil regime ($\chi \ll 1$), expanding the nonlocal jump generator $\mathcal{L}_{\phi}$ in moments of recoil jump converts the integral operator into a local differential Kramers-Moyal series~\cite{Kramers1940, Moyal1949, Risken1989}, whose second-order truncation yields Fokker-Planck diffusion.


Second, we identify an analytically closed asymptotic moment hierarchy in the strong-field quantum regime ($\chi \gg 1$). Because the differential emission rate scales as $r^{-1/3}$ at large $\chi$, transforming to the fractional longitudinal coordinate $x \equiv r^{1/3}$ converts the 1D backward operator into a strict step-down operator in powers of $x$. Restricted to the high-$\chi$ sub-ensemble prior to radiative cooling and hard-recoil leakage into $\chi \lesssim 1$, any finite set of moments of $x$ obeys a closed, lower-triangular linear system of ordinary differential equations that can be integrated recursively without closure assumptions.

Third, we apply $\mathcal{L}_\phi$ to the longitudinal third central moment to analyze the breakdown of Gaussian symmetry in low-order moment models. Even in the deterministic classical limit, nonlinear radiative cooling breaks Gaussian invariance immediately because higher-energy electrons radiate faster than lower-energy electrons, while in the quantum regime initial skewness generation is dominated by third-order discrete photon recoil. Over extended evolution, competing stochastic straggling and pile-up at low energies reverse the skewness from negative at onset to strongly positive at late times, causing standard Gaussian and narrow-beam closures \cite{Ridgers2017} to misestimate cooling of the high-energy tail. Introducing a four-moment maximum-entropy (MaxEnt) closure \cite{Levermore1996} that retains the dynamic coupling between skewness and kurtosis reduces late-time energy-spread errors from $15.2\%$ to $0.6\%$ in our benchmark tests.

Fourth, transforming to canonical transverse momentum removes classical Lorentz advection and reduces the 3D $g_\perp$ kinetic equation to a pure jump system. Integrating the resulting discretized equations on logarithmic momentum grids via sparse matrix exponentials eliminates Monte Carlo sampling noise and rate-table interpolation errors, resolving fine phase-space features such as conical transverse recoil dispersion, sub-cycle asymmetry, and low-density spectral tails, while direct comparisons of both 1D $g(r,\phi)$ and 3D $g_\perp(r,\mathbf{p}_\perp,\phi)$ against 3D QED \textsc{epoch} simulations validate the reduced kinetic equations.

The remainder of this paper is organized as follows. Section~\ref{sec:kinetic} introduces the invariant particle-counting measure on null phase hypersurfaces and derives the spatially reduced Boltzmann--Vlasov equation. Section~\ref{sec:g_distributions} defines the light-front reduced distribution functions $g$ and $g_\perp$, while Section~\ref{sec:governing_eqs} derives their governing integro-differential kinetic equations. Section~\ref{sec:moments} establishes the backward evolution operator $\mathcal{L}_\phi$, covariant four-momentum and covariance transport identities, and the ultrarelativistic reduction to laboratory-frame energy moments (detailed in Appendix~\ref{app:ridgers}). Section~\ref{sec:asymptotics} examines analytical asymptotic limits, including the low-$\chi$ Fokker--Planck reduction and the closed $x=r^{1/3}$ hierarchy at $\chi\gg 1$. Section~\ref{sec:closures} analyzes radiation-induced skewness generation and benchmarks two-, three-, and four-moment closures. Finally, Section~\ref{sec:numerics} presents deterministic longitudinal and in-plane kinetic benchmarks against 3D QED \textsc{epoch} simulations using the matrix-exponential solver detailed in Appendix~\ref{app:numerics}.

\section{Kinetic Equation and the Counting Measure}
\label{sec:kinetic}

Formulating an exact, first-principles kinetic theory requires careful consideration of relativistic space-time geometry \cite{Debbasch2001, Fauth2021, Seipt2023, Seipt2018}. Standard non-relativistic kinetic transport measures particle density within spatial volumes at a constant coordinate time $t$, i.e., $\dif N = f(t, \mathbf{x}, \mathbf{p})\,\dif^3x\,\dif^3p$. Under Lorentz transformations, a constant-time hypersurface $t = \text{const}$ maps to a hypersurface that is non-simultaneous in other reference frames. A frame-independent counting procedure must explicitly reference the hypersurface $\Sigma$ across which worldlines are counted \cite{Debbasch2001}.

Consider a worldline distribution function $f_w(Q)$ with state $Q = (x^\mu, p^\mu)$. The invariant number of worldlines with four-momentum $p^\mu$ crossing an infinitesimal hypersurface element $\dif\Sigma_\mu$ is given by:
\begin{equation}
\dif N = f_w(Q)\,p^\mu \dif\Sigma_\mu \frac{\dif^3p}{p^0},
\label{eq:worldline_count}
\end{equation}
where $\dif P = \dif^3p / p^0$ is the Lorentz-invariant momentum-space measure. For a constant-time hypersurface $\dif \Sigma_\mu = \delta_\mu^0\,\dif^3x$, Eq.~(\ref{eq:worldline_count}) reduces to $\dif N = f(t, \mathbf{x}, \mathbf{p})\,\dif^3x\,\dif^3p$, identifying $f_w$ as the standard scalar distribution function $f(x,p)$.

In a prescribed plane-wave field propagating along wavevector $k^\mu = \omega(1, 1, 0, 0)$ with $k^2 = k_\mu k^\mu = 0$, the vector potential $A^\mu(\phi)$ depends exclusively on the invariant phase coordinate:
\begin{equation}
\phi = k \cdot x = k_\mu x^\mu = \omega(t - x).
\label{eq:phase_def}
\end{equation}
Because the proper-time derivative of phase is $\dif\phi/\dif\tau = k \cdot u = (k \cdot p)/m > 0$, phase $\phi$ increases monotonically along every physical electron worldline \cite{DiPiazza2008, NeitzDiPiazza2014}. Consequently, each particle worldline intersects the null phase hypersurface $\Sigma_\phi \equiv \{x^\mu \mid k \cdot x = \phi\}$ exactly once. The normal four-vector to $\Sigma_{\phi}$ is proportional to $k_{\mu}$, yielding $d\Sigma_{\mu}=k_{\mu}\,d\sigma\,d^{2}x_{\perp}$, where $x_{\perp}=(y,z)$ represents the transverse spatial plane and $\sigma \equiv l \cdot x = (t+x)/(2\omega)$ (with differential $d\sigma = l \cdot dx$, defined via an auxiliary null four-vector $l^{\mu}$ satisfying $l^{2}=0$ and $k \cdot l = 1$) is the conjugate light-front coordinate along the wave propagation direction.

Substituting $\dif\Sigma_\mu$ into Eq.~(\ref{eq:worldline_count}) yields the exact phase-crossing counting measure:
\begin{equation}
\dif N = f(x, p)\,(k \cdot p)\,\dif P\,\dif\sigma\,\dif^2x_\perp = f(x, p)\,(k \cdot p)\,\frac{\dif^3p}{p^0}\,\dif\sigma\,\dif^2x_\perp.
\label{eq:counting_measure}
\end{equation}
The factor $r \equiv k \cdot p$ acts as an exact geometric weight associated with particle flux across the null hypersurface $\Sigma_\phi$.

In a plane-wave laser background, the spacetime dependence of the four-potential $A^\mu(\phi)$ enters exclusively through the invariant phase $\phi = k \cdot x = k_\mu x^\mu$ \cite{DiPiazza2012, Elkina2011}, where $k^\mu$ is the lightlike wavevector of the laser field ($k^2 = k_\mu k^\mu = 0$). In this background, the one-particle distribution function $f(x,p)$ evolves according to the covariant relativistic Boltzmann equation,
\begin{equation}\label{eq:covariant_vlasov}
p^\mu \frac{\partial f}{\partial x^\mu} + e F^{\mu\nu}(\phi) p_\nu \frac{\partial f}{\partial p^\mu} = \mathcal{C}[f],
\end{equation}
where $e$ is the particle charge ($e < 0$ for electrons), $F^{\mu\nu}(\phi) = k^\mu A'^\nu(\phi) - k^\nu A'^\mu(\phi)$ is the external electromagnetic field tensor defined in terms of $A'^\mu(\phi) \equiv \dif A^\mu / \dif\phi$, and $\mathcal{C}[f]$ denotes the QED radiation (collision) operator. Although $\mathcal{C}[f]$ is evaluated below within the local constant field approximation (LCFA) \cite{Ritus1985, NeitzDiPiazza2014, Fedotov2023}, the hypersurface reduction itself holds for any linear radiation operator that is independent of the coordinates $(\sigma, x_\perp)$ along $\Sigma_\phi$. Beyond the LCFA, however, phase-resolved QED emission kernels depend non-locally on the field history over the formation length and can take locally negative values due to interference; casting $\mathcal{C}[\overline{f}]$ into the phase-local Markovian gain--loss form of Sec.~\ref{sec:governing_eqs} therefore requires a $\phi$-local transition rate.


To project out the spatial degrees of freedom along surfaces of constant laser phase $\Sigma_{\phi}$, we decompose the spacetime coordinates as
\begin{equation}
x^{\mu}=\phi l^{\mu}+\sigma k^{\mu}+x_{\perp}^{\mu},
\end{equation}
where $k\cdot x_{\perp}=l\cdot x_{\perp}=0$, so that the convective derivative splits as $p^{\mu}\partial_{\mu}=(k\cdot p)\partial_{\phi}+(l\cdot p)\partial_{\sigma}+p_{\perp}^{\mu}\partial_{x_{\perp}^{\mu}}$. Defining the spatially integrated distribution function
\begin{equation}\label{eq:vlasov_reduced}
\overline{f}(\phi, p) \equiv \int \dif\sigma\,\dif^2x_\perp\,f(x, p),
\end{equation}
we integrate Eq.~\eqref{eq:covariant_vlasov} over $(\sigma, x_\perp)$ across $\Sigma_\phi$. Assuming vanishing integrated particle flux through the spatial boundaries at infinity, the total derivatives in $\sigma$ and $x_\perp$ drop out. Moreover, because both the prescribed plane-wave field $F^{\mu\nu}(\phi)$ and the linear emission operator $\mathcal{C}[f]$ are independent of $(\sigma, x_\perp)$, they commute with the hypersurface integration, yielding the closed phase-dependent kinetic equation:
\begin{equation}\label{eq:kinetic_bar}
(k \cdot p)\frac{\partial \overline{f}}{\partial \phi} + e F^{\mu\nu}(\phi) p_\nu \frac{\partial \overline{f}}{\partial p^\mu} = \mathcal{C}[\overline{f}].
\end{equation}
Crucially, this reduction does not rely on assuming a spatially homogeneous local slab; it holds exactly for spatially localized or inhomogeneous bunches provided boundary fluxes vanish and self-consistent mean-field backreaction is negligible.

The total particle count $N$ crossing $\Sigma_\phi$ is rigorously conserved throughout phase evolution:
\begin{equation}
N = \int \dif P\,(k \cdot p)\,\bar{f}(\phi, p) = \text{const}.
\label{eq:particle_conservation}
\end{equation}
We define the phase-crossing ensemble average for any physical quantity $\psi(p)$ as:
\begin{equation}
\langle \psi \rangle_\phi \equiv \frac{1}{N} \int \dif P\,(k \cdot p)\,\bar{f}(\phi, p)\,\psi(p).
\label{eq:ensemble_average}
\end{equation}
The quantity $\mathcal{P}(\phi, p) \equiv \bar{f}(\phi, p) / N$ acts as a normalized probability density with respect to the flux measure $\dif \mu_P = (k \cdot p)\,\dif P$.

\section{Light-Front Reduced Distributions (\texorpdfstring{$g$}{g} and \texorpdfstring{$g_\perp$}{g perp})}
\label{sec:g_distributions}

To establish a computationally efficient and mathematically transparent framework, we introduce light-front momentum coordinates. Using $k^\mu = \omega(1, 1, 0, 0)$, the light-front longitudinal momentum component is:
\begin{equation}
r \equiv k \cdot p = \omega(p^0 - p^x).
\label{eq:r_def}
\end{equation}
The full four-momentum components are parametrized by $r$ and the transverse momentum vector $\mathbf{p}_\perp = (p_y, p_z)$:
\begin{equation}
p^- = \frac{r}{\omega} = p^0 - p^x, \qquad p^+ = p^0 + p^x = \frac{m^2 + p_\perp^2}{p^-}, \qquad \mathbf{p}_\perp = (p_y, p_z).
\label{eq:p_components}
\end{equation}
The invariant momentum-space volume element transforms to:
\begin{equation}
\dif P = \frac{\dif^2p_\perp\,\dif p^-}{p^-} = \frac{\dif r\,\dif^2p_\perp}{r}.
\label{eq:dP_lightfront}
\end{equation}
Substituting Eq.~(\ref{eq:dP_lightfront}) into the counting measure $\dif N = (k \cdot p)\bar{f}\,\dif P$ gives:
\begin{equation}
\dif N = \bar{f}(\phi, r, \mathbf{p}_\perp)\,\dif r\,\dif ^2p_\perp.
\label{eq:dN_simplified}
\end{equation}
Equation~(\ref{eq:dN_simplified}) reveals that $\bar{f}(\phi, r, \mathbf{p}_\perp)$ is directly weighted by light-front longitudinal momentum $r$.


We now introduce two primary reduced distribution functions that form the core of this kinetic theory:
\begin{enumerate}
\item \textbf{The 3D Reduced Distribution Function} $g_\perp(r, \mathbf{p}_\perp, \phi)$:
\begin{equation}
g_\perp(r, \mathbf{p}_\perp, \phi) \equiv \frac{\bar{f}(\phi, r, \mathbf{p}_\perp)}{r}.
\label{eq:g_perp_def}
\end{equation}
\item \textbf{The 1D Longitudinal Distribution Function} $g(r, \phi)$:
\begin{equation}
g(r, \phi) \equiv \int \dif ^2p_\perp\,g_\perp(r, \mathbf{p}_\perp, \phi) = \int \dif P\,\delta(r - k \cdot p)\,\bar{f}(\phi, p).
\label{eq:g_1d_def}
\end{equation}
\end{enumerate}

In general, $g_\perp(r, p_y, p_z, \phi)$ is three-dimensional in momentum space at each phase $\phi$, as required for elliptically or circularly polarized waves where both transverse components $(p_y, p_z)$ are driven by $\mathbf{A}'_\perp(\phi)$. When the laser is linearly polarized along a fixed direction, such as $\mathbf{A}_\perp(\phi) = A_y(\phi)\hat{\mathbf{y}}$ with $A_z(\phi) = 0$, no Lorentz force acts along $z$. Because the LCFA emission rate depends on the laser field solely through $|\mathbf{a}'(\phi)|$ and collinear photon recoil scales $p_z \mapsto (1-\eta)p_z$ independently of $p_y$, the orthogonal transverse momentum decouples and can be integrated out to yield a 2D in-plane reduced distribution,
\begin{equation}
\tilde g(r, p_y, \phi) \equiv \int_{-\infty}^{\infty} \dif p_z\, g_\perp(r, p_y, p_z, \phi).
\label{eq:g_y_2d_def}
\end{equation}
In particular, for an incoming beam with negligible momentum spread along $z$, $g_\perp(r, p_y, p_z, \phi) = \tilde g(r, p_y, \phi)\delta(p_z)$ is preserved exactly throughout the interaction. This exact reduction from 3D to 2D momentum space underpins the deterministic in-plane solver in Appendix~\ref{app:numerics} and the phase-space benchmarks in Sec.~\ref{sec:numerics}.

Using $g_\perp$ and $g$, phase-crossing ensemble averages [Eq.~(\ref{eq:ensemble_average})] reduce to straightforward scalar integrations without weight denominators:
\begin{equation}
\langle \psi(r, \mathbf{p}_\perp) \rangle_\phi = \frac{1}{N} \int_0^\infty \dif r \int \dif ^2p_\perp\,r\,g_\perp(r, \mathbf{p}_\perp, \phi)\,\psi(r, \mathbf{p}_\perp),
\label{eq:avg_g_perp}
\end{equation}
\begin{equation}
\langle \psi(r) \rangle_\phi = \frac{1}{N} \int_0^\infty \dif r\,r\,g(r, \phi)\,\psi(r).
\label{eq:avg_g_1d}
\end{equation}
Particle number conservation across phase hypersurfaces simplifies to:
\begin{equation}
N = \int_0^\infty \dif r \int \dif ^2p_\perp\,r\,g_\perp(r, \mathbf{p}_\perp, \phi) = \int_0^\infty \dif r\,r\,g(r, \phi) = \text{const}.
\label{eq:N_g_conservation}
\end{equation}

By focusing directly on $g_\perp(r, \mathbf{p}_\perp, \phi)$ or $g(r, \phi)$, the phase evolution is expressed entirely in terms of physical momentum grid variables, avoiding full 6D or 3D coordinate-space tracking.

\section{Exact Governing Equations for \texorpdfstring{$g_\perp$}{g perp} and \texorpdfstring{$g$}{g}}
\label{sec:governing_eqs}

In high-intensity laser fields, electron momentum changes via two mechanisms: classical Lorentz force advection and stochastic QED photon emission (nonlinear Compton scattering). Throughout this work, we neglect secondary electron--positron pair production via the nonlinear Breit--Wheeler process \cite{BellKirk2008,Elkina2011,Ridgers2014}, so that nonlinear Compton scattering simply redistributes electrons in momentum space and the total electron count $N$ in Eq.~\eqref{eq:particle_conservation} remains strictly conserved. Physically, this single-species description applies directly at moderate quantum parameters ($\chi \lesssim 1$), where pair creation is exponentially suppressed, as well as in short-pulse or thin-target geometries where emitted photons escape before converting into pairs. When extending our analytical asymptotics to $\chi \gg 1$ in Sec.~\ref{sec:asymptotics}, we maintain this restriction to isolate pure radiation-reaction recoil, noting that pair cascades could be incorporated by coupling analogous light-front transport equations for photons and positrons without altering the electron emission operator below.

In the LCFA, the QED photon emission operator $\mathcal{C}[\bar{f}]$ is written in gain-loss form:
\begin{equation}
\mathcal{C}[\bar{f}](p) = \int \dif P_i\,(k \cdot p_i)\bar{f}(p_i)\mathcal{K}_\phi(p_i, p) - (k \cdot p)\bar{f}(p)\int \dif P_f\,\mathcal{K}_\phi(p, p_f),
\label{eq:C_gain_loss}
\end{equation}
where $\mathcal{K}_\phi(p_i, p_f)\,\dif P_f\,\dif \phi$ represents the differential transition probability for a parent electron with momentum $p_i$ to emit a photon and enter momentum volume $\dif P_f$ over phase interval $\dif \phi$.

Let $\eta = (k \cdot q_\gamma) / (k \cdot p_i)$ denote the light-front momentum fraction carried away by the emitted photon ($0 \le \eta \le 1$), and let $s \equiv 1 - \eta$ be the remaining momentum fraction. For ultrarelativistic electrons ($\gamma \gg 1$), photon emission in the LCFA is strongly beamed within a narrow cone of characteristic opening angle $\mathcal{O}(\gamma^{-1})$ around the instantaneous electron trajectory. Neglecting this $\mathcal{O}(\gamma^{-1})$ angular spread, an approximation also standard in QED-PIC Monte Carlo routines \cite{Ridgers2014,Gonoskov2015}, implies that the emitted photon carries off a proportional transverse momentum $\mathbf{q}_{\gamma,\perp} = \eta\mathbf{p}_{i,\perp}$ (up to momentum exchange with the laser along $k^\mu$). Under this collinear light-front recoil approximation, the child electron momentum $R_\eta(p_i)$ is uniquely determined by $\eta$ via
\begin{equation}
R_\eta^\mu(p_i) = (1 - \eta)p_i^\mu + \frac{m^2 \eta(2 - \eta)}{2(1 - \eta)(k \cdot p_i)} k^\mu,
\label{eq:recoil_map}
\end{equation}
which strictly preserves the on-shell condition $R_\eta^2 = m^2$ and yields the transverse scaling $\mathbf{p}_{f,\perp} = (1 - \eta)\mathbf{p}_{i,\perp} = s \mathbf{p}_{i,\perp}$.

The differential phase emission rate per unit fraction $\dif \eta$ is given by \cite{Ritus1985,NeitzDiPiazza2014}:
\begin{equation}
W_\phi(\phi, r, \eta) \equiv \frac{\dif W_\phi}{\dif \eta} = \frac{\alpha}{\sqrt{3}\pi} \left(\frac{m^2}{r}\right) \left[ \left(1 - \eta + \frac{1}{1 - \eta}\right) K_{2/3}(y) - \int_y^\infty K_{1/3}(x)\,\dif x \right],
\label{eq:W_phi_rate}
\end{equation}
where $\alpha \approx 1/137$ is the fine-structure constant, $K_\nu(\cdot)$ are modified Bessel functions of the second kind, and $y$ is defined via the local quantum nonlinearity parameter $\chi(\phi)$:
\begin{equation}
y = \frac{2\eta}{3\chi(\phi)(1 - \eta)}, \qquad \chi(\phi) = \frac{r |\mathbf{a}'(\phi)|}{m^2}, \qquad \mathbf{a}(\phi) = \frac{e\mathbf{A}_\perp(\phi)}{m}.
\label{eq:chi_def}
\end{equation}
Note that the factor $m^2/r$ renders $W_\phi$ dimensionless.

The transition kernel $\mathcal{K}_\phi$ is expressed via delta functions in light-front coordinates as:
\begin{equation}
\mathcal{K}_\phi(p_i, p_f) = \int_0^1 \dif \eta\,W_\phi(\phi, k \cdot p_i, \eta)\,\delta_P(p_f - R_\eta(p_i)),
\label{eq:kernel_delta}
\end{equation}
where $\delta_P(p_f - R_\eta(p_i)) = r_f\,\delta(r_f - s r_i)\,\delta^{(2)}(\mathbf{p}_{f,\perp} - s \mathbf{p}_{i,\perp})$, with $s = 1 - \eta$.

We choose Lorenz gauge $A^\mu(\phi) = (0, 0, \mathbf{A}_\perp(\phi))$ with $k \cdot A' = 0$. The classical Lorentz advection term reduces to:
\begin{equation}
e F^{\mu\nu} p_\nu \frac{\partial \bar{f}}{\partial p^\mu} = -e (k \cdot p) \mathbf{A}'_\perp \cdot \nabla_{p_\perp} \bar{f} = -e r \mathbf{A}'_\perp \cdot \nabla_{p_\perp} \bar{f}.
\label{eq:lorentz_term}
\end{equation}
Dividing the reduced Vlasov equation (\ref{eq:kinetic_bar}) by $r = k \cdot p$ yields:
\begin{equation}
\frac{\partial \bar{f}}{\partial \phi} - e \mathbf{A}'_\perp \cdot \nabla_{p_\perp} \bar{f} = \frac{\mathcal{C}[\bar{f}]}{r}.
\label{eq:vlasov_divided}
\end{equation}
Substituting $\bar{f} = r g_\perp$ into Eq.~(\ref{eq:vlasov_divided}) and explicitly evaluating the gain and loss integrals under scaling $r_i = r/s$, $\mathbf{p}_{i,\perp} = \mathbf{p}_\perp / s$ (with Jacobian $\dif r_i\,\dif ^2p_{i,\perp} = s^{-3}\,\dif r\,\dif ^2p_\perp$) gives the exact 3D governing kinetic equation for $g_\perp$:
\begin{equation}
\frac{\partial g_\perp}{\partial \phi} - e \mathbf{A}'_\perp \cdot \nabla_{p_\perp} g_\perp = \int_0^1 \dif \eta \left[ \frac{W_\phi(\phi, r/s, \eta)}{s^4}\,g_\perp\!\left(\frac{r}{s}, \frac{\mathbf{p}_\perp}{s}, \phi\right) - W_\phi(\phi, r, \eta)\,g_\perp(r, \mathbf{p}_\perp, \phi) \right],
\label{eq:g_perp_governing}
\end{equation}
where $s = 1 - \eta$.

Next, we integrate Eq.~(\ref{eq:g_perp_governing}) over all transverse momenta $\mathbf{p}_\perp$. By the divergence theorem, the classical field drift term vanishes identically:
\begin{equation}
\int \dif ^2p_\perp \left( -e \mathbf{A}'_\perp \cdot \nabla_{p_\perp} g_\perp \right) = 0.
\label{eq:drift_vanishes}
\end{equation}
Evaluating the transverse integral on the right-hand side using $\int \dif ^2p_\perp\,g_\perp(r/s, \mathbf{p}_\perp/s, \phi) = s^2 g(r/s, \phi)$ yields the exact decoupled 1D longitudinal kinetic equation for $g$:
\begin{equation}
\frac{\partial g(r, \phi)}{\partial \phi} = \int_0^1 \dif \eta \left[ \frac{W_\phi(\phi, r/s, \eta)}{s^2}\,g\!\left(\frac{r}{s}, \phi\right) - W_\phi(\phi, r, \eta)\,g(r, \phi) \right].
\label{eq:g_1d_governing}
\end{equation}

It is useful to distinguish the forward evolution of the reduced densities from the corresponding evolution of observables. We therefore introduce the forward operator
\begin{equation}
\mathcal{L}^{+}_\phi[g_\perp]
=
e\mathbf{A}'_\perp\cdot\nabla_{\mathbf p_\perp}g_\perp
+\int_0^1\dif \eta\,
\left[
\frac{W_\phi(\phi,r/s,\eta)}{s^4}
g_\perp\!\left(\frac{r}{s},
\frac{\mathbf p_\perp}{s},\phi\right)
-W_\phi(\phi,r,\eta)g_\perp(r,\mathbf p_\perp,\phi)
\right],
\end{equation}
where \(s=1-\eta\). The governing equations can then be written compactly as
\begin{equation}
\frac{\partial g_\perp}{\partial\phi}
=\mathcal{L}^{+}_\phi[g_\perp],
\qquad
\frac{\partial g}{\partial\phi} =\int d^2p_\perp\,\mathcal L_\phi^+[g_\perp].
\label{eq:forward_equations}
\end{equation}
This is the forward operator acting on the reduced distribution densities. Its dual operator acts on observables and generates the exact evolution equations for ensemble averages, as shown in Section~\ref{sec:moments}.

Equations~(\ref{eq:g_perp_governing}) and (\ref{eq:g_1d_governing}) constitute exact mathematical statements of light-front kinetic evolution. Equation~(\ref{eq:g_1d_governing}) demonstrates that the longitudinal distribution $g(r, \phi)$ evolves independently of transverse field dynamics. Both equations are numerically solvable given an initial distribution $g_\perp$ or $g$ and a prescribed plane-wave waveform. Consequently, this direct integration scheme provides a deterministic benchmark method (see Appendix~\ref{app:numerics}) complementary to particle-in-cell (PIC) codes such as \textsc{epoch}.

\section{Exact Moment Equations}\label{sec:moments}

\subsection{Backward Operator and Mean Four-Momentum and Covariance}

The forward operators introduced in Section~\ref{sec:governing_eqs} act on distribution densities. To derive exact evolution equations for observables, we introduce their dual, or backward, operator \(\mathcal{L}_\phi\), defined by
\begin{equation}
\mathcal{L}_\phi\psi
\equiv
-e\mathbf{A}'_\perp\cdot\nabla_{\mathbf p_\perp}\psi
+\int_0^1\dif \eta\,
W_\phi(\phi,r,\eta)
\left[
\psi(sr,s\mathbf p_\perp)-\psi(r,\mathbf p_\perp)
\right].
\label{eq:generator}
\end{equation}
Here \(\psi=\psi(r,\mathbf p_\perp,\phi)\) is an arbitrary sufficiently regular observable. The first term describes the classical transverse momentum advection, while the integral
accounts for the change in the observable due to stochastic photon emission.

The backward operator \(\mathcal{L}_\phi\) is dual to the forward operator \(\mathcal{L}_\phi^+\) with respect to the particle-counting measure. Assuming that the distribution
decays sufficiently rapidly at large transverse momentum, integration by parts gives
\begin{equation}
\int_0^\infty\dif r\int\dif ^2p_\perp\,
r\,\psi\,\mathcal{L}_\phi^+[g_\perp]
=
\int_0^\infty\dif r\int\dif ^2p_\perp\,
r\,g_\perp\,\mathcal{L}_\phi\psi.
\label{eq:dual_perp}
\end{equation}
For observables depending only on \(r\), integration over transverse momentum yields the corresponding identity
\begin{equation}
\int_0^\infty\dif r\,
r\,\psi(r)\,\mathcal{L}_\phi^+[g]
=
\int_0^\infty\dif r\,
r\,g(r,\phi)\,\mathcal{L}_\phi\psi(r),
\label{eq:dual_1d}
\end{equation}
where the backward operator acting on longitudinal observables takes the form
\begin{equation}
\mathcal{L}_\phi\psi(r)
=
\int_0^1\dif \eta\,
W_\phi(\phi,r,\eta)
\left[\psi(sr)-\psi(r)\right].
\label{eq:generator_1d}
\end{equation}

The cancellation of the gain-term Jacobians in these identities follows directly from the particle-counting measure. For the longitudinal equation, the change of variables \(r=su\) gives \(r\,\dif r=s^2u\,\dif u\), cancelling the factor \(s^{-2}\) in the forward gain term. For the transversely resolved equation, the simultaneous scaling
\(r=su\), \(\mathbf p_\perp=s\mathbf q_\perp\) gives \(r\,\dif r\,\dif ^2p_\perp=s^4u\,\dif u\,\dif ^2q_\perp\), cancelling the corresponding factor \(s^{-4}\). Thus the backward operator contains no additional Jacobian factors.

Using the ensemble averages defined in Eqs.~(\ref{eq:avg_g_perp}) and (\ref{eq:avg_g_1d}), the duality relations yield the exact evolution equation
\begin{equation}
\frac{\dif }{\dif \phi}
\langle\psi\rangle_\phi
=
\left\langle
\frac{\partial\psi}{\partial\phi}
+\mathcal{L}_\phi\psi
\right\rangle_\phi.
\label{eq:observable_evolution}
\end{equation}

For observables without explicit phase dependence, the first term inside the average in Eq.~\eqref{eq:observable_evolution} vanishes. This framework provides exact evolution equations for arbitrary moment functions. We illustrate its application by deriving the evolution of the mean four-momentum and its covariance.

From the collinear recoil map in Eq.~\eqref{eq:recoil_map}, a single photon emission carrying light-front fraction $\eta$ shifts the electron four-momentum by
\begin{equation}
\Delta p^{\mu}(\eta, p) \equiv R_{\eta}^{\mu}(p) - p^{\mu} = -\eta p^{\mu} + \frac{m^{2}}{r}\beta(\eta)k^{\mu}, \qquad \beta(\eta) \equiv \frac{\eta(2-\eta)}{2(1-\eta)}.
\end{equation}
To express the integrated collision terms compactly, we define the spectral recoil moments of the phase transition rate $W_{\phi}(\phi, r, \eta)$ as
\begin{align}
A_{j}(\phi, r) &\equiv \int_{0}^{1} d\eta\, \eta^{j} W_{\phi}(\phi, r, \eta), & B(\phi, r) &\equiv \int_{0}^{1} d\eta\, \beta(\eta) W_{\phi}(\phi, r, \eta), \nonumber\\
C_{1}(\phi, r) &\equiv \int_{0}^{1} d\eta\, \eta\beta(\eta) W_{\phi}(\phi, r, \eta), & C_{2}(\phi, r) &\equiv \int_{0}^{1} d\eta\, \beta(\eta)^{2} W_{\phi}(\phi, r, \eta).
\end{align}

To evaluate the action of $\mathcal{L}_{\phi}$ [Eq.~\eqref{eq:generator}] on $\psi = p^{\mu}$, observe from Eq.~\eqref{eq:p_components} that $p^{0} = \frac{1}{2}[r/\omega + \omega(m^{2} + p_{\perp}^{2})/r]$ and $p^{x} = \frac{1}{2}[\omega(m^{2} + p_{\perp}^{2})/r - r/\omega]$, so $\nabla_{p_{\perp}} p^{0} = \nabla_{p_{\perp}} p^{x} = \omega p_{\perp}/r$ at fixed $r$, while $\partial p_{i,\perp}/\partial p_{j,\perp} = \delta_{ij}$. In Lorenz gauge $A^{\mu}(\phi) = (0, 0, A_{\perp}(\phi))$ with $F^{\mu\nu} = k^{\mu}A^{\prime\nu} - k^{\nu}A^{\prime\mu}$, the classical advection term coincides with the covariant Lorentz force:
\begin{equation}
-e A_{\perp}^{\prime}(\phi) \cdot \nabla_{p_{\perp}} p^{\mu} = \frac{e}{r} F^{\mu\nu}(\phi) p_{\nu}.
\end{equation}
Combining the classical advection and quantum emission integrals in Eq.~\eqref{eq:generator} defines the single-particle phase-drift four-vector
\begin{equation}
V^{\mu}(\phi, p) \equiv \mathcal{L}_{\phi} p^{\mu} = \frac{e}{r} F^{\mu\nu}(\phi) p_{\nu} - A_{1}(\phi, r) p^{\mu} + \frac{m^{2}}{r} B(\phi, r) k^{\mu}.
\end{equation}
Since $\partial_{\phi} p^{\mu} = 0$, Eq.~\eqref{eq:observable_evolution} yields the exact evolution equation for the mean four-momentum:
\begin{equation}
\frac{d\langle p^{\mu} \rangle_{\phi}}{d\phi} = \langle V^{\mu} \rangle_{\phi}.
\end{equation}

Next, denote $\bar{p}^{\mu}(\phi) \equiv \langle p^{\mu} \rangle_{\phi}$ and $\delta p^{\mu} \equiv p^{\mu} - \bar{p}^{\mu}$, and define the four-momentum covariance tensor across the phase hypersurface $\Sigma_{\phi}$ as
\begin{equation}
\Sigma^{\mu\nu}(\phi) \equiv \langle \delta p^{\mu} \delta p^{\nu} \rangle_{\phi} = \langle p^{\mu} p^{\nu} \rangle_{\phi} - \bar{p}^{\mu} \bar{p}^{\nu}.
\end{equation}
Because classical advection acts by the Leibniz rule on $p^{\mu} p^{\nu}$, whereas a discrete recoil changes $p^{\mu} p^{\nu}$ by $\Delta p^{\mu} p^{\nu} + p^{\mu} \Delta p^{\nu} + \Delta p^{\mu} \Delta p^{\nu}$, applying $\mathcal{L}_{\phi}$ to the quadratic observable $\psi = p^{\mu} p^{\nu}$ gives
\begin{equation}
\mathcal{L}_{\phi}(p^{\mu} p^{\nu}) = p^{\mu} V^{\nu} + p^{\nu} V^{\mu} + Q^{\mu\nu},
\end{equation}
where the quantum recoil diffusion tensor $Q^{\mu\nu}(\phi, p)$ is
\begin{align}
Q^{\mu\nu}(\phi, p) &\equiv \int_{0}^{1} d\eta\, W_{\phi}(\phi, r, \eta)\, \Delta p^{\mu} \Delta p^{\nu} \nonumber\\
&= A_{2} p^{\mu} p^{\nu} - \frac{m^{2}}{r} C_{1} (p^{\mu} k^{\nu} + p^{\nu} k^{\mu}) + \frac{m^{4}}{r^{2}} C_{2} k^{\mu} k^{\nu}.
\end{align}
Applying Eq.~\eqref{eq:observable_evolution} to $\psi = p^{\mu} p^{\nu}$ therefore yields
\begin{equation}
\frac{d\langle p^{\mu} p^{\nu} \rangle_{\phi}}{d\phi} = \langle p^{\mu} V^{\nu} + p^{\nu} V^{\mu} + Q^{\mu\nu} \rangle_{\phi}.
\end{equation}
Subtracting $\frac{d}{d\phi}(\bar{p}^{\mu}\bar{p}^{\nu}) = \bar{p}^{\mu}\langle V^{\nu} \rangle_{\phi} + \langle V^{\mu} \rangle_{\phi}\bar{p}^{\nu}$ and using $\langle \delta p^{\mu} \rangle_{\phi} = 0$ gives the exact covariance evolution identity
\begin{align}
\frac{d\Sigma^{\mu\nu}}{d\phi} &= \langle \delta p^{\mu} V^{\nu} + \delta p^{\nu} V^{\mu} + Q^{\mu\nu} \rangle_{\phi} \nonumber\\
&= \mathrm{Cov}_{\phi}(p^{\mu}, V^{\nu}) + \mathrm{Cov}_{\phi}(p^{\nu}, V^{\mu}) + \langle Q^{\mu\nu} \rangle_{\phi},
\end{align}
where $\mathrm{Cov}_{\phi}(X, Y) \equiv \langle XY \rangle_{\phi} - \langle X \rangle_{\phi} \langle Y \rangle_{\phi}$ denotes the phase-crossing covariance. Note that because $A_{j}$, $B$, $C_{1}$, and $C_{2}$ depend nonlinearly on $r = k \cdot p$, $\langle p^{\mu} V^{\nu} \rangle_{\phi} \neq \langle p^{\mu} \rangle_{\phi} \langle V^{\nu} \rangle_{\phi}$ in general; these relations are exact kinematic identities rather than a closed finite-dimensional ODE system.

Projecting the four-vector identities onto light-front longitudinal and transverse coordinates separates classical acceleration from stochastic recoil. Contracting with $k_{\mu}$ (and $k_{\mu}k_{\nu}$), and using $k_{\mu}F^{\mu\nu} = 0$ together with $k^{2} = 0$, eliminates both the Lorentz force and the longitudinal mass-shell recoil corrections proportional to $k^{\mu}$:
\begin{equation}
\frac{d\langle r \rangle_{\phi}}{d\phi} = -\langle r A_{1} \rangle_{\phi}, \qquad \frac{d\,\mathrm{Var}_{\phi}(r)}{d\phi} = -2\,\mathrm{Cov}_{\phi}(r, r A_{1}) + \langle r^{2} A_{2} \rangle_{\phi},
\end{equation}
where $\mathrm{Var}_{\phi}(r) \equiv \mathrm{Cov}_{\phi}(r, r)$. For the transverse momentum components $p_{\perp} = (p_{y}, p_{z})$, where $k_{\perp} = 0$ and $\frac{e}{r} F^{i\nu} p_{\nu} = -e A_{i,\perp}^{\prime}(\phi)$ is independent of momentum, projecting onto $i, j \in \{y, z\}$ gives
\begin{align}
\frac{d\langle p_{i,\perp} \rangle_{\phi}}{d\phi} &= -e A_{i,\perp}^{\prime}(\phi) - \langle A_{1} p_{i,\perp} \rangle_{\phi}, \\
\frac{d\,\mathrm{Cov}_{\phi}(p_{i,\perp}, p_{j,\perp})}{d\phi} &= -\mathrm{Cov}_{\phi}(p_{i,\perp}, A_{1} p_{j,\perp}) - \mathrm{Cov}_{\phi}(p_{j,\perp}, A_{1} p_{i,\perp}) + \langle A_{2} p_{i,\perp} p_{j,\perp} \rangle_{\phi}.
\end{align}
In particular, for a single transverse component (e.g., $i = j = y$), the variance evolves according to $\frac{d\,\mathrm{Var}_{\phi}(p_{y})}{d\phi} = -2\,\mathrm{Cov}_{\phi}(p_{y}, A_{1} p_{y}) + \langle A_{2} p_{y}^{2} \rangle_{\phi}$.

Finally, an initially cold, monoenergetic beam at phase $\phi = \phi_{0}$ provides a direct local check of these identities. Setting
\begin{equation}
g_{\perp, 0}(r, p_{\perp}) = \frac{N}{r_{0}}\delta(r - r_{0})\delta^{(2)}(p_{\perp} - p_{\perp 0}),
\end{equation}
the ensemble begins with sharp four-momentum $p_{0}^{\mu} = p^{\mu}(r_{0}, p_{\perp 0})$ and vanishing covariance $\Sigma^{\mu\nu}(\phi_{0}) = 0$. Since $\delta p^{\mu} = 0$ identically at $\phi_{0}$, the initial derivatives reduce to
\begin{equation}
\left.\frac{d\langle p^{\mu} \rangle_{\phi}}{d\phi}\right|_{\phi_{0}} = V^{\mu}(\phi_{0}, p_{0}), \qquad \left.\frac{d\Sigma^{\mu\nu}}{d\phi}\right|_{\phi_{0}} = Q^{\mu\nu}(\phi_{0}, p_{0}).
\end{equation}
Over a small phase interval $\Delta\phi$, the longitudinal mean and variance therefore expand as
\begin{align}
\langle r \rangle_{\phi_{0} + \Delta\phi} &= r_{0} - r_{0} A_{1}(\phi_{0}, r_{0})\Delta\phi + \mathcal{O}(\Delta\phi^{2}), \\
\mathrm{Var}_{\phi}(r)\big|_{\phi_{0} + \Delta\phi} &= r_{0}^{2} A_{2}(\phi_{0}, r_{0})\Delta\phi + \mathcal{O}(\Delta\phi^{2}).
\end{align}
Wherever the emission rate is non-zero ($A_{2} > 0$), stochastic recoil immediately generates a positive momentum spread, confirming directly that an initially cold distribution does not remain a delta function.

\subsection{Moment Hierarchy and Closure Conditions}\label{sec:hierarchy}

The backward operator $\mathcal{L}_\phi$ introduced in Eq.~(\ref{eq:generator}) allows for a direct derivation of the evolution equations for arbitrary joint moments of the longitudinal momentum variable $r$ and transverse momentum $\mathbf{p}_\perp$.

Consider a general observable $\psi(r, \mathbf{p}_\perp) = r^u \mathbf{p}_\perp^\beta$, where $\beta = (\beta_1, \beta_2)$ is a multi-index and $\mathbf{p}_\perp^\beta = p_{1,\perp}^{\beta_1} p_{2,\perp}^{\beta_2}$ with order $|\beta| = \beta_1 + \beta_2$. Applying the backward operator $\mathcal{L}_\phi$ to $\psi$ yields
\begin{equation}
\mathcal{L}_\phi\left(r^u \mathbf{p}_\perp^\beta\right)
= -e\mathbf{A}'_\perp \cdot \nabla_{\mathbf{p}_\perp}\left(r^u \mathbf{p}_\perp^\beta\right)
+ \int_0^1 \dif \eta\, W_\phi(\phi,r,\eta)\left[(sr)^u (s\mathbf{p}_\perp)^\beta - r^u \mathbf{p}_\perp^\beta\right],
\end{equation}
where $s = 1 - \eta$. The classical advection term reduces to
\begin{equation}
-e\mathbf{A}'_\perp \cdot \nabla_{\mathbf{p}_\perp}\left(r^u \mathbf{p}_\perp^\beta\right)
= \sum_i \beta_i D_i r^u \mathbf{p}_\perp^{\beta - e_i},
\quad \text{with} \quad D_i = -e A'_{i,\perp},
\end{equation}
while the stochastic quantum emission term simplifies to
\begin{equation}
\int_0^1 \dif \eta\, W_\phi(\phi,r,\eta)\left[s^{u+|\beta|} - 1\right] r^u \mathbf{p}_\perp^\beta
= -\Lambda_{u+|\beta|}(\phi,r)\, r^u \mathbf{p}_\perp^\beta.
\end{equation}
Here we have defined the cumulative loss rate kernel
\begin{equation}
\Lambda_k(\phi,r) \equiv \int_0^1 \dif \eta\, W_\phi(\phi,r,\eta) \left[1 - (1-\eta)^k\right].
\label{eq:Lambda_def}
\end{equation}
Combining these contributions into Eq.~(\ref{eq:observable_evolution}) gives the exact joint moment evolution equation
\begin{equation}
\frac{\dif }{\dif \phi}\left\langle r^u \mathbf{p}_\perp^\beta \right\rangle_\phi
= \sum_i \beta_i D_i \left\langle r^u \mathbf{p}_\perp^{\beta - e_i} \right\rangle_\phi
- \left\langle r^u \mathbf{p}_\perp^\beta \, \Lambda_{u+|\beta|}(\phi,r) \right\rangle_\phi .
\label{eq:joint_moment_evolution}
\end{equation}

For pure longitudinal moments $\psi(r) = r^n$ ($|\beta| = 0$), the advection term vanishes. Expanding $(1-\eta)^n - 1 = \sum_{j=1}^n (-1)^j \binom{n}{j} \eta^j$ in Eq.~(\ref{eq:generator_1d}) yields the equivalent binomial form
\begin{equation}
\frac{\dif }{\dif \phi}\left\langle r^n \right\rangle_\phi
= -\left\langle r^n \Lambda_n(\phi,r) \right\rangle_\phi
= \sum_{j=1}^n (-1)^j \binom{n}{j} \left\langle r^n A_j(\phi,r) \right\rangle_\phi,
\end{equation}
where $A_j(\phi,r) \equiv \int_0^1 \dif \eta\, W_\phi(\phi,r,\eta)\,\eta^j$ denotes the $j$-th moment of the emission rate.

The transition rate $W_\phi$ factors into an overall scale and a function of the local quantum parameter $\chi$:
\begin{equation}
W_\phi(\phi,r,\eta) = \frac{\alpha m^2}{\sqrt{3}\pi r} F(\eta,\chi),
\end{equation}
with spectral function
\begin{equation}
F(\eta,\chi) = \left(s + \frac{1}{s}\right) K_{2/3}(y) - \int_y^\infty K_{1/3}(z)\,\dif z,
\qquad y = \frac{2\eta}{3\chi s}.
\end{equation}
Factoring out the $1/r$ dependence from Eq.~(\ref{eq:Lambda_def}) gives $\Lambda_k(\phi,r) = \frac{\alpha m^2}{\sqrt{3}\pi r} \lambda_k(\chi)$, where
\begin{equation}
\lambda_k(\chi) \equiv \int_0^1 \dif \eta\, F(\eta,\chi) \left[1 - (1-\eta)^k\right].
\end{equation}
Substituting this into Eq.~(\ref{eq:joint_moment_evolution}) yields the explicit evolution system:
\begin{equation}
\frac{\dif }{\dif \phi}\left\langle r^u \mathbf{p}_\perp^\beta \right\rangle_\phi
= \sum_i \beta_i D_i \left\langle r^u \mathbf{p}_\perp^{\beta - e_i} \right\rangle_\phi
- \frac{\alpha m^2}{\sqrt{3}\pi} \left\langle r^{u-1} \mathbf{p}_\perp^\beta \lambda_{u+|\beta|}(\chi) \right\rangle_\phi,
\qquad k = u + |\beta|.
\end{equation}

In a plane wave, $\mathbf{a} = (e/m)\mathbf{A}_\perp$ and the local quantum parameter is $\chi = r |\mathbf{a}'| / m^2$. In terms of the operator $\mathcal{L}_\phi$, a finite set of moment observables $\mathcal{V}$ closes under evolution if and only if $\mathcal{L}_\phi(\mathcal{V}) \subseteq \mathcal{V}$. Because $\lambda_k(\chi)$ depends nonlinearly on $\chi$ (and hence nonlinearly on $r$), $\mathcal{L}_\phi$ maps standard polynomial moments into non-polynomial functions of $r$. Consequently, the finite moment hierarchy does not close in general.

The ultrarelativistic limit discussed in Section~\ref{sec:ur_limit} alone is insufficient to close the finite-$\chi$ hierarchy. However, in the low-$\chi$ regime, appropriate choices of variables allow closed hierarchies within leading-order asymptotic expansions, as developed in Section~\ref{sec:low_chi_limit}.

Unlike classical kinetic theory with elastic binary collisions, where one expands in inverse collision frequency $\nu^{-1}$ (small Knudsen number) around a nontrivial local equilibrium satisfying $\mathcal{C}[f_0] = 0$, the QED radiation reaction operator in Eq.~\eqref{eq:C_gain_loss} describes irreversible photon emission into an unpopulated radiation field without inverse absorption. Because every emission strictly decreases the light-front momentum $r = k \cdot p$, no nontrivial non-negative distribution $f_0 \ge 0$ satisfies $\mathcal{C}[f_0] = 0$ in a nonvanishing electromagnetic field (proven rigorously in Appendix~\ref{app:non_trivial}). In this setting, the dimensionless effective emission frequency (photon multiplicity per unit laser phase) scales as $\nu_{\mathrm{eff}} \sim \int_0^1 d\eta\, W_{\phi} \sim \alpha |a'(\phi)|$ for $\chi \lesssim 1$, while the fractional momentum recoil per emission is controlled independently by $\chi$. Perturbative expansions therefore proceed either in $\nu_{\mathrm{eff}} \ll 1$ around the \emph{initial} collisionless distribution (the single-emission Born regime) or in the small-recoil parameter $\chi \ll 1$ around deterministic Landau-Lifshitz characteristics via the Kramers-Moyal expansion of Sec.~\ref{sec:low_chi_limit}, rather than around a stationary collisional equilibrium.

\subsection{Ultrarelativistic Reduction}
\label{sec:ur_limit}

To connect our covariant light-front moment equations with standard laboratory-frame radiation-reaction models, we express the electron Lorentz factor $\gamma \equiv p^{0}/m$ in terms of the light-front variables $(r, p_{\perp})$ using Eq.~\eqref{eq:p_components}:
\begin{equation}
\gamma(r, p_{\perp}) = \frac{1}{2m}\left[\frac{r}{\omega} + \frac{\omega(m^{2} + p_{\perp}^{2})}{r}\right].
\end{equation}
Under the collinear recoil map $R_{\eta}^{\mu}(p)$ in Eq.~\eqref{eq:recoil_map}, a single photon emission with light-front fraction $\eta$ shifts the electron Lorentz factor by
\begin{equation}
\gamma(R_{\eta}(p)) - \gamma(p) = \Delta\gamma = -\eta\gamma + \frac{m\omega}{r}\beta(\eta), \qquad \beta(\eta) = \frac{\eta(2-\eta)}{2(1-\eta)}.
\end{equation}
Since $\partial_{\phi}\gamma = 0$ and $\nabla_{p_{\perp}}\gamma = \omega p_{\perp}/(mr)$ at fixed $r$, applying the backward operator $\mathcal{L}_{\phi}$ [Eq.~\eqref{eq:generator}] to $\psi = \gamma$ gives $\mathcal{L}_{\phi}\gamma = l_{\gamma} - \Gamma_{\gamma}$, where the classical energy-gain rate and quantum energy-loss rate per unit phase are
\begin{equation}
l_{\gamma}(\phi, r, p_{\perp}) \equiv \frac{e}{mr}F^{0\nu}(\phi)p_{\nu} = -\frac{e\omega}{mr}p_{\perp}\cdot A_{\perp}^{\prime}(\phi), \qquad
\Gamma_{\gamma}(\phi, r, p_{\perp}) \equiv \gamma A_{1}(\phi, r) - \frac{m\omega}{r}B(\phi, r).
\end{equation}
By Eq.~\eqref{eq:observable_evolution}, the mean Lorentz factor across $\Sigma_{\phi}$ evolves exactly as
\begin{equation}
\frac{d\langle \gamma \rangle_{\phi}}{d\phi} = \langle l_{\gamma} - \Gamma_{\gamma} \rangle_{\phi}.
\end{equation}

For the energy variance $\sigma_{\gamma}^{2} \equiv \langle \gamma^{2} \rangle_{\phi} - \langle \gamma \rangle_{\phi}^{2}$, using $(\gamma + \Delta\gamma)^{2} - \gamma^{2} = 2\gamma\Delta\gamma + (\Delta\gamma)^{2}$ together with $-e A_{\perp}^{\prime}\cdot\nabla_{p_{\perp}}(\gamma^{2}) = 2\gamma l_{\gamma}$ yields $\mathcal{L}_{\phi}\gamma^{2} = 2\gamma(l_{\gamma} - \Gamma_{\gamma}) + Q_{\gamma}$, where
\begin{equation}
Q_{\gamma}(\phi, r, p_{\perp}) \equiv \int_{0}^{1} d\eta\, W_{\phi}(\phi, r, \eta)\left[-\eta\gamma + \frac{m\omega}{r}\beta(\eta)\right]^{2} = \gamma^{2}A_{2} - 2\gamma\frac{m\omega}{r}C_{1} + \left(\frac{m\omega}{r}\right)^{2}C_{2}.
\end{equation}
Subtracting $\frac{d}{d\phi}(\langle \gamma \rangle_{\phi}^{2}) = 2\langle \gamma \rangle_{\phi}\langle l_{\gamma} - \Gamma_{\gamma} \rangle_{\phi}$ gives the exact phase-evolution identity for the energy spread:
\begin{equation}
\frac{d\sigma_{\gamma}^{2}}{d\phi} = 2\,\mathrm{Cov}_{\phi}(\gamma, l_{\gamma}) - 2\,\mathrm{Cov}_{\phi}(\gamma, \Gamma_{\gamma}) + \langle Q_{\gamma} \rangle_{\phi}.
\end{equation}

In the ultrarelativistic, strongly counter-propagating limit ($\gamma \gg 1$, $|p_{\perp}| \ll |p^{x}|$ with $p^{x} < 0$), we have $r \simeq 2\omega m\gamma$, so the mass-shell recoil correction satisfies $\frac{(m\omega/r)\beta(\eta)}{\eta\gamma} \simeq \frac{1+s}{4s\gamma^{2}} \ll 1$ away from the endpoint $s = 1-\eta \to 0$. Neglecting these $\mathcal{O}(\gamma^{-2})$ recoil terms gives $\Delta\gamma \simeq -\eta\gamma$, $\Gamma_{\gamma} \simeq \gamma A_{1}$, and $Q_{\gamma} \simeq \gamma^{2}A_{2}$. Transforming from wave phase $\phi$ to laboratory time $t$ via $d\phi/dt = r/(m\gamma)$---derived in Appendix~\ref{app:ridgers}---recovers the standard laboratory-frame energy-moment equations of Ridgers \textit{et al.}~\cite{Ridgers2017} (restoring factors of $c$):
\begin{equation}
\frac{d\langle \gamma \rangle_{t}}{dt} = -\frac{\langle g(\chi)P_{\mathrm{cl}} \rangle_{t}}{mc^{2}}, \qquad
\frac{d\sigma_{\gamma}^{2}}{dt} = -\frac{2\langle \delta\gamma\, g(\chi)P_{\mathrm{cl}} \rangle_{t}}{mc^{2}} + \frac{\langle S \rangle_{t}}{m^{2}c^{4}},
\end{equation}
where $\delta\gamma \equiv \gamma - \langle \gamma \rangle_{t}$, $P_{\mathrm{cl}}$ is the classical radiated power, $g(\chi)$ is the quantum Gaunt factor, and $S$ is the stochastic diffusion source. Although exact within the ultrarelativistic collinear model, these equations remain unclosed because $g(\chi)P_{\mathrm{cl}}$ and $S$ are non-polynomial functions of $\gamma$; evaluating their ensemble averages requires either solving the full kinetic equation or introducing a distribution-shape closure, as analyzed in Sec.~\ref{sec:closures}.

\section{Analytical Asymptotic Limits}
\label{sec:asymptotics}

\subsection{Low-$\chi$ Limit: Classical Landau--Lifshitz and Fokker--Planck Limits}
\label{sec:low_chi_limit}

In the weak-quantum regime ($\chi \ll 1$), we obtain a controlled differential approximation to the backward operator $\mathcal{L}_\phi$ of Eq.~(\ref{eq:generator_1d}) via a Kramers--Moyal expansion. Although $\eta \in [0, 1]$ is an integration variable spanning the full kinematic range, formally Taylor expanding a smooth observable $\psi(sr) = \psi((1-\eta)r)$ around $\eta = 0$ inside the integral yields
\begin{equation}
\psi((1-\eta)r) - \psi(r) = \sum_{j=1}^\infty \frac{(-1)^j}{j!} \eta^j r^j \frac{\dif ^j \psi}{\dif r^j}.
\end{equation}
Substituting this expansion into Eq.~(\ref{eq:generator_1d}) converts $\mathcal{L}_\phi$ into an infinite-order differential operator weighted by the spectral emission moments $A_j(\phi, r)$:
\begin{equation}
\mathcal{L}_\phi \psi(r) = \sum_{j=1}^\infty \frac{(-1)^j}{j!} r^j A_j(\phi, r) \frac{\dif ^j \psi}{\dif r^j}
= -r A_1 \frac{\dif \psi}{\dif r} + \frac{r^2 A_2}{2}\frac{\dif ^2\psi}{\dif r^2} - \frac{r^3 A_3}{6}\frac{\dif ^3\psi}{\dif r^3} + \dots,
\label{eq:generator_expansion}
\end{equation}
where
\begin{equation}
A_j(\phi, r) \equiv \int_0^1 \dif \eta\,\eta^j W_\phi(\phi, r, \eta).
\label{eq:A_j_def}
\end{equation}
Crucially, this series is ordered and truncated not by $\eta$ itself, which is integrated out, but by the smallness of $\chi \ll 1$: because the modified Bessel functions in $W_\phi(\phi, r, \eta)$ exponentially suppress the emission kernel for $y = \frac{2\eta}{3\chi(1-\eta)} \gtrsim 1$, each integrated moment scales as $A_j(\phi, r) = \mathcal{O}(\chi^{j+1})$, establishing an asymptotic hierarchy in powers of $\chi$.

To evaluate these moments asymptotically as $\chi \to 0$, we introduce the rescaled variable $y = \eta / [b(1-\eta)]$, where $b \equiv \frac{3}{2}\chi = \frac{3 r |\mathbf{a}'|}{2m^2}$. In terms of $y$, the moments $A_j$ factorize to leading order into
\begin{equation}
A_j(\phi, r) = P_0 \, b^{j+1} \mathcal{M}_j \left[1 + \mathcal{O}(\chi)\right],
\qquad P_0 = \frac{\alpha m^2}{\sqrt{3}\pi r},
\label{eq:A_j_asymptotic}
\end{equation}
where the dimensionless Mellin-type spectral constants $\mathcal{M}_j$ are given analytically by
\begin{equation}
\mathcal{M}_j \equiv \int_0^\infty \dif y\,y^j \left[ 2 K_{2/3}(y) - \int_y^\infty K_{1/3}(z)\,\dif z \right]
= \frac{2^j}{j+1}\Gamma\left(\frac{3j+1}{6}\right)\Gamma\left(\frac{3j+11}{6}\right).
\label{eq:M_j_def}
\end{equation}
Evaluating Eq.~(\ref{eq:A_j_asymptotic}) for $j = 1, 2$ yields:
\begin{equation}
A_1(\phi, r) = \frac{2\alpha m^2}{3r}\chi^2 \left[1 + \mathcal{O}(\chi)\right],
\qquad
A_2(\phi, r) = \frac{55 \alpha m^2}{24\sqrt{3}\,r}\chi^3 \left[1 + \mathcal{O}(\chi)\right].
\label{eq:A1_A2_explicit}
\end{equation}

\subsubsection{Classical Trajectories and the $h$-Function: Di Piazza (2008)}

Retaining only the leading term in $\mathcal{L}_\phi$ ($\mathcal{L}_\phi \psi \approx -r A_1 \psi'$) describes continuous, deterministic longitudinal energy loss. Expressed in terms of the plane-wave parameter $\chi = r |\mathbf{a}'| / m^2$, the operator reduces to
\begin{equation}
\mathcal{L}_\phi \psi = -\frac{2\alpha |\mathbf{a}'|^2}{3m^2} r^2 \frac{\dif \psi}{\dif r} \equiv -C_{\text{cl}}(\phi) r^2 \frac{\dif \psi}{\dif r},
\label{eq:l_classic}
\end{equation}
where $C_{\text{cl}}(\phi) \equiv \frac{2\alpha |\mathbf{a}'(\phi)|^2}{3m^2}$. Along a deterministic characteristic, the trajectory obeys
\begin{equation}
\frac{\dif r}{\dif \phi} = -C_{\text{cl}}(\phi) r^2
\implies \frac{\dif }{\dif \phi}\left(\frac{1}{r}\right) = C_{\text{cl}}(\phi),
\end{equation}
which integrates directly to
\begin{equation}
\frac{1}{r(\phi)} - \frac{1}{r(\phi_0)} = \int_{\phi_0}^\phi C_{\text{cl}}(\varphi)\,\dif \varphi.
\end{equation}

To compare with the classical solution of Di Piazza~\cite{DiPiazza2008}, we define the scaling function $h(\phi)$ via $r(\phi) = r_0 / h(\phi)$, with initial reference momentum $r_0 = m \omega \rho_0$ and light-cone variable $\rho = n \cdot u$. Using our dimensionless phase $\phi = \omega (n \cdot x)$ (where Di Piazza uses the dimensional phase $n \cdot x$), the function $h(\phi)$ takes the explicit form
\begin{equation}
h(\phi) = 1 + r_0 \int_{\phi_0}^\phi C_{\text{cl}}(\varphi)\,\dif \varphi
= 1 + \frac{2\alpha \omega \rho_0}{3m} \int_{\phi_0}^\phi |\mathbf{a}'(\varphi)|^2\,\dif \varphi.
\end{equation}
Changing the integration variable to $\varphi / \omega = n \cdot x$ reproduces Eq.~(9) of Ref.~\cite{DiPiazza2008}, including its frequency conventions, recovering the classical longitudinal radiation reaction force in the Landau--Lifshitz (LL) limit. Note that recovering the complete LL four-vector dynamics requires field-gradient terms, which are not generated by the local emission kernel $W_\phi$.

If we retain the exact first spectral moment rather than its asymptotic limit, $A_1 = \frac{2\alpha m^2}{3r}\chi^2 g(\chi)$, where $g(\chi)$ is the quantum correction (Gaunt factor). The continuous drift then becomes
\begin{equation}
\frac{\dif r}{\dif \phi} = -C_{\text{cl}}(\phi) r^2 g(\chi),
\qquad
\frac{\dif h}{\dif \phi} = r_0 C_{\text{cl}}(\phi) \, g\!\left(\frac{r_0 |\mathbf{a}'|}{m^2 h}\right).
\end{equation}
This highlights that the Gaunt factor $g(\chi)$ originates specifically from a spectral moment of $W_\phi$, rather than acting as a multiplicative factor fronting the full collision operator. Furthermore, this deterministic drift approximation completely neglects quantum stochastic broadening.

\subsubsection{Classical Distribution Evolution: Neitz and Di Piazza (2014)}

Neitz and Di Piazza~\cite{NeitzDiPiazza2014} analyzed the evolution of the full electron distribution under classical drift. Defining the classical backward operator $\mathcal{L}_\phi^{\text{cl}} \psi = -C_{\text{cl}}(\phi) r^2 \psi'$ and using the particle count density $n_r(r, \phi) = r g(r, \phi)$, duality gives
\begin{equation}
\int_0^\infty \psi(r) \, \frac{\partial n_r}{\partial \phi} \, \dif r
= -\int_0^\infty C_{\text{cl}}(\phi) r^2 n_r \, \frac{\dif \psi}{\dif r} \, \dif r
= \int_0^\infty \frac{\partial}{\partial r} \left( C_{\text{cl}}(\phi) r^2 n_r \right) \psi(r) \, \dif r.
\end{equation}
Because this relation holds for arbitrary test functions $\psi$ with compact support, we obtain the conservation laws
\begin{equation}
\frac{\partial n_r}{\partial \phi} = \frac{\partial}{\partial r} \left( C_{\text{cl}} r^2 n_r \right),
\qquad
\frac{\partial g}{\partial \phi} = \frac{C_{\text{cl}}}{r} \frac{\partial}{\partial r} \left( r^3 g \right),
\end{equation}
matching Eqs.~(11)--(13) of Ref.~\cite{NeitzDiPiazza2014}.

Solving this transport equation via characteristics with $\Phi(\phi) \equiv \int_{\phi_0}^\phi C_{\text{cl}}(\varphi)\,\dif \varphi$ gives the initial characteristic coordinate $r_0(r,\phi) = r / (1 - r\Phi)$. Enforcing count conservation $r_0 g_0(r_0)\,\dif r_0 = r g(r,\phi)\,\dif r$ yields
\begin{equation}
g(r, \phi) = \frac{g_0\left[r / (1 - r\Phi)\right]}{(1 - r\Phi)^3},
\label{eq:classical_characteristic_g}
\end{equation}
in accordance with Eqs.~(17)--(19) of Ref.~\cite{NeitzDiPiazza2014}. Note that when expressed in terms of the light-cone momentum variable $p_- = r/\omega$, their distribution $g(\phi, p_-)$ features a denominator raised to the second power; in our formulation for $g(r,\phi)$, the additional power of $(1 - r\Phi)$ arises from the transformation of the count density $n_r = r g$.

\subsubsection{Quantum Stochastic Diffusion and Order Matching: Niel et al. (2018)}

To go beyond classical continuous drift, two distinct quantum corrections must be considered:
\begin{enumerate}
    \item Reinstating higher-order spectral moments ($A_2, A_3, \dots$), where $A_2$ acts as a diffusive quantum recoil term.
    \item Retaining higher-order $\chi$-corrections within the expansion of the spectral moments $A_j(\phi, r)$ themselves.
\end{enumerate}
Crucially, these two corrections must be applied simultaneously to maintain consistent asymptotic orders. As shown by Eq.~(\ref{eq:A1_A2_explicit}), the second moment $A_2 = \mathcal{O}(\chi^3)$ is of the exact same asymptotic order in $\chi$ as the first quantum correction to $A_1$.

Truncating the backward operator $\mathcal{L}_\phi$ after the first two Kramers--Moyal terms yields
\begin{equation}
\mathcal{L}_\phi \psi \approx -r A_1 \frac{\dif \psi}{\dif r} + \frac{1}{2} r^2 A_2 \frac{\dif ^2\psi}{\dif r^2}.
\end{equation}
Applying duality yields the advection--diffusion Fokker--Planck equation for the particle count density:
\begin{equation}
\frac{\partial n_r}{\partial \phi} = \frac{\partial}{\partial r}\left( r A_1 n_r \right) + \frac{1}{2}\frac{\partial^2}{\partial r^2}\left( r^2 A_2 n_r \right),
\label{eq:fokker_planck}
\end{equation}
recovering the quantum stochastic diffusion framework of Niel et al.~\cite{Niel2018}. Retaining full, non-expanded spectral moments $A_1$ and $A_2$ is conceptually distinct from expanding both coefficients order-by-order in $\chi$; analytical or numerical comparisons must ensure matching asymptotic orders across drift and diffusion terms.

\subsection{Large-$\chi$ Asymptotic Hierarchy}
\label{sec:large_chi_limit}

In the strong-field quantum regime ($\chi \gg 1$), the local quantum parameter $\chi = r |\mathbf{a}'| / m^2$ becomes large throughout the main photon emission band. In this limit, the argument $y = \frac{2\eta}{3\chi(1-\eta)}$ of the modified Bessel functions in the spectral rate $F(\eta, \chi)$ satisfies $y \ll 1$. Substituting the small-argument asymptotic expansion $K_{2/3}(y) \sim 2^{-1/3}\Gamma(2/3) y^{-2/3}$ into the spectral distribution yields
\begin{equation}
F(\eta, \chi) \sim \frac{3^{2/3}\Gamma(2/3)}{2} \chi^{2/3} \eta^{-2/3} \left[ (1-\eta)^{5/3} + (1-\eta)^{-1/3} \right] \left[1 + \mathcal{O}(y^{2/3})\right].
\end{equation}
Expressing $\chi$ in terms of $r$ and inserting this expansion into the transition rate $W_\phi(\phi, r, \eta) = \frac{\alpha m^2}{\sqrt{3}\pi r} F(\eta, \chi)$ shows that the rate scales as $r^{-1/3}$:
\begin{equation}
W_\phi(\phi, r, \eta) \sim \frac{\alpha m^2}{\sqrt{3}\pi} \left( \frac{|\mathbf{a}'|}{m^2} \right)^{2/3} r^{-1/3} \, \frac{3^{2/3}\Gamma(2/3)}{2} \eta^{-2/3} \left[ (1-\eta)^{5/3} + (1-\eta)^{-1/3} \right].
\label{eq:W_large_chi}
\end{equation}

The fractional power $r^{-1/3}$ suggests introducing the transformed longitudinal momentum variable
\begin{equation}
x \equiv r^{1/3} \implies r = x^3.
\end{equation}
To determine the evolution of moments of $x$, we evaluate the action of the 1D backward operator $\mathcal{L}_\phi$ from Eq.~(\ref{eq:generator_1d}) on observables $\psi(r) = r^{n/3} = x^n$ for integers $n \ge 1$:
\begin{equation}
\mathcal{L}_\phi(x^n) = \int_0^1 \dif \eta\, W_\phi(\phi, r, \eta) \left[ (1-\eta)^{n/3} - 1 \right] x^n.
\end{equation}
Substituting Eq.~(\ref{eq:W_large_chi}) into this expression factors out one power of $x$, since $r^{-1/3} x^n = x^{n-1}$:
\begin{equation}
\mathcal{L}_\phi(x^n) = -\frac{\alpha m^2}{\sqrt{3}\pi} c_{n/3} \left( \frac{|\mathbf{a}'|}{m^2} \right)^{2/3} x^{n-1},
\label{eq:large_chi_generator_action}
\end{equation}
where the dimensionless coefficients $c_k$ (for $k = n/3$) are defined by
\begin{equation}
c_k \equiv \frac{3^{2/3}\Gamma(2/3)}{2} \int_0^1 \dif \eta\,\eta^{-2/3}\left[(1-\eta)^{5/3} + (1-\eta)^{-1/3}\right]\left[1 - (1-\eta)^k\right].
\label{eq:c_k_def}
\end{equation}
In terms of the Euler Beta function $B(a, b) = \frac{\Gamma(a)\Gamma(b)}{\Gamma(a+b)}$, $c_k$ admits the exact closed form
\begin{equation}
c_k = \frac{3^{2/3}\Gamma(2/3)}{2} \left[ B\left(\frac{1}{3}, \frac{8}{3}\right) - B\left(\frac{1}{3}, \frac{8}{3} + k\right) + B\left(\frac{1}{3}, \frac{2}{3}\right) - B\left(\frac{1}{3}, \frac{2}{3} + k\right) \right].
\end{equation}

Applying the master evolution relation $\frac{\dif }{\dif \phi}\langle x^n \rangle_\phi = \langle \mathcal{L}_\phi x^n \rangle_\phi$ from Eq.~(\ref{eq:observable_evolution}) yields a closed, lower-triangular scalar moment hierarchy:
\begin{equation}
\frac{\dif \langle x^n \rangle_\phi}{\dif \phi} = -\frac{\alpha m^2}{\sqrt{3}\pi} c_{n/3} \left( \frac{|\mathbf{a}'(\phi)|}{m^2} \right)^{2/3} \langle x^{n-1} \rangle_\phi, \qquad n \ge 1.
\label{eq:large_chi_hierarchy}
\end{equation}

Unlike the general moment system in Section~\ref{sec:hierarchy}, which fails to close due to non-polynomial dependencies on $r$, the change of variable $x = r^{1/3}$ in the asymptotic limit $\chi \gg 1$ maps the operator into a strict step-down operator $\mathcal{L}_\phi(x^n) \propto x^{n-1}$. Consequently, any finite moment vector $\mathbf{X}_N = (\langle x^1 \rangle_\phi, \langle x^2 \rangle_\phi, \dots, \langle x^N \rangle_\phi)^T$ forms an exactly closed, lower-triangular linear ODE system that can be integrated recursively starting from $n = 1$.

Despite this exact algebraic closure, Eq.~(\ref{eq:large_chi_hierarchy}) has a narrow domain of physical validity and does not serve as a standalone global evolution model for an electron ensemble. First, radiative cooling rapidly lowers the electron momenta, driving the bulk population out of the $\chi \gg 1$ regime (and in an oscillatory plane wave, $\chi(\phi) \propto |\mathbf{a}'(\phi)|$ also vanishes near field nodes). Second, and more fundamentally, the large-$\chi$ emission kernel in Eq.~(\ref{eq:W_large_chi}) exhibits a pronounced hard-photon peak proportional to $(1-\eta)^{-1/3}$ as $\eta \to 1$. Consequently, even at the very first emission event, a substantial fraction of electrons undergoes a hard recoil with $1 - \eta \lesssim \chi^{-1}$, dropping immediately to $\chi' = (1-\eta)\chi \lesssim 1$, where the small-$y$ approximation $y = \frac{2\eta}{3\chi(1-\eta)} \ll 1$ breaks down.

Equation~(\ref{eq:large_chi_hierarchy}) is therefore applicable only to short-time transient evolution before significant cooling and hard-recoil leakage occur. If one tracks only the sub-ensemble remaining in the $\chi \gg 1$ region, it behaves as an open, particle-losing subsystem that continuously leaks probability into $\chi \lesssim 1$ (introducing an additional sink term into the moment equations), so evolving the full distribution over extended times requires the complete Bessel kernel of Section~\ref{sec:governing_eqs}.

\section{Non-Gaussian Dynamics and Moment Closures}
\label{sec:closures}

\subsection{Analytical Generation of Skewness}

While the moment evolution identities derived in Sec.~\ref{sec:moments} are exact, closing them requires additional assumptions on the behaviour of the evolution equation and its moments. A Gaussian two-moment closure prescribes the distribution through its evolving mean and variance, imposing zero skewness and excess kurtosis. We examine whether these shape constraints are preserved by the kinetic evolution.

Using the backward operator $\mathcal{L}_{\phi}$ from Eq.~\eqref{eq:generator}, we can demonstrate directly that radiation reaction destroys Gaussian symmetry immediately. Define the longitudinal mean, variance, and third and fourth central moments with respect to the phase-crossing average [Eq.~\eqref{eq:avg_g_1d}] as
\begin{equation}
\mu \equiv \langle r \rangle_{\phi}, \qquad
\sigma_{r}^{2} \equiv \langle (r - \mu)^{2} \rangle_{\phi}, \qquad
\kappa_{3,r} \equiv \langle (r - \mu)^{3} \rangle_{\phi}, \qquad
\mu_{4,r} \equiv \langle (r - \mu)^{4} \rangle_{\phi},
\end{equation}
along with the standardized skewness $\tilde{\kappa}_{3} \equiv \kappa_{3,r}/\sigma_{r}^{3}$ and excess kurtosis $\tilde{\kappa}_{4} \equiv \mu_{4,r}/\sigma_{r}^{4} - 3$.

Consider first the deterministic classical limit of Eq.~\eqref{eq:l_classic}, $\mathcal{L}_{\phi}^{\mathrm{cl}}\psi = -C_{\mathrm{cl}}(\phi)r^{2}\psi^{\prime}$ with $C_{\mathrm{cl}}(\phi) = \frac{2\alpha |a^{\prime}(\phi)|^{2}}{3m^{2}}$, so that $\mu^{\prime} = -C_{\mathrm{cl}}\langle r^{2} \rangle_{\phi}$. Differentiating $\kappa_{3,r} = \langle (r-\mu)^{3} \rangle_{\phi}$ via Eq.~\eqref{eq:observable_evolution}---accounting for the phase variation of the moving center $\mu(\phi)$---gives
\begin{equation}
\frac{d\kappa_{3,r}}{d\phi} = 3\left\langle (r - \mu)^{2}(\mathcal{L}_{\phi}^{\mathrm{cl}} r - \mu^{\prime}) \right\rangle_{\phi} = -3C_{\mathrm{cl}}(\phi)\,\mathrm{Cov}_{\phi}\!\left((r - \mu)^{2}, r^{2}\right).
\end{equation}
Writing $r^{2} = (r-\mu)^{2} + 2\mu(r-\mu) + \mu^{2}$ expands this covariance into
\begin{equation}
\frac{d\kappa_{3,r}}{d\phi} = -3C_{\mathrm{cl}}(\phi)\left[2\mu\kappa_{3,r} + \mu_{4,r} - \sigma_{r}^{4}\right].
\end{equation}
On an initially Gaussian distribution, $\kappa_{3,r,0} = 0$ and $\mu_{4,r,0} = 3\sigma_{r,0}^{4}$, yielding
\begin{equation}
\left.\frac{d\kappa_{3,r}}{d\phi}\right|_{\phi_{0}} = -6C_{\mathrm{cl}}(\phi_{0})\sigma_{r,0}^{4} < 0.
\end{equation}
For any non-zero initial spread and non-zero field, deterministic radiation reaction immediately drives the distribution into negative skewness. Since $r > 0$, an untruncated Gaussian is understood as a narrow-beam approximation with negligible negative tail; the same conclusion holds for a Gaussian truncated symmetrically about $\mu_{0}$ within $r > 0$, where $\kappa_{3,r,0} = 0$ and $\mu_{4,r,0} - \sigma_{r,0}^{4} = \mathrm{Var}_{\phi}[(r-\mu_{0})^{2}] > 0$. In the strongly counter-propagating ultrarelativistic limit ($r \simeq 2\omega m\gamma$), the identical non-preservation applies to an energy Gaussian. Physically, higher-energy electrons radiate more strongly and cool faster than lower-energy electrons, compressing the upper side of the distribution and immediately breaking its symmetry.

When full stochastic quantum emission is retained via Eq.~\eqref{eq:generator_1d}, expanding $\mathcal{L}_{\phi}[(r-\mu)^{3}]$ yields the exact identity
\begin{equation}
\frac{d\kappa_{3,r}}{d\phi} = -3\,\mathrm{Cov}_{\phi}\!\left((r - \mu)^{2}, r A_{1}\right) + 3\left\langle (r - \mu) r^{2} A_{2} \right\rangle_{\phi} - \left\langle r^{3} A_{3} \right\rangle_{\phi}.
\end{equation}
The three terms represent spectral deformation from differential mean energy loss ($A_{1}$), momentum-dependent variance recoil ($A_{2}$), and third-order discrete recoil ($A_{3}$).

Evaluating these three contributions on an initially symmetric Gaussian distribution of relative width $\delta \equiv \sigma_{r,0}/\mu_{0} \ll 1$ clarifies their relative roles:
\begin{align}
-3\,\mathrm{Cov}_{0}\!\left((r - \mu_{0})^{2}, r A_{1}\right) &\simeq -3\left.\frac{\partial^{2}(r A_{1})}{\partial r^{2}}\right|_{\mu_{0}}\sigma_{r,0}^{4} = \mathcal{O}(\delta^{4}), \label{eq:fix_sign_problem}\\
3\left\langle (r - \mu_{0}) r^{2} A_{2} \right\rangle_{0} &\simeq 3\left.\frac{\partial(r^{2} A_{2})}{\partial r}\right|_{\mu_{0}}\sigma_{r,0}^{2} = \mathcal{O}(\delta^{2}) > 0, \\
-\left\langle r^{3} A_{3} \right\rangle_{0} &\simeq -\mu_{0}^{3} A_{3}(\phi_{0}, \mu_{0}) = \mathcal{O}(1) < 0.
\end{align}
Eq.~\eqref{eq:fix_sign_problem} $<0$ for the parameter used in the constant-field benchmark of this section ($\chi_{0} = 0.27$, $\delta = 0.05$). The third-order discrete jump term $-\langle r^{3} A_{3}\rangle_{0}$ dominates the initial skewness generation, exceeding the positive variance-recoil term by more than an order of magnitude ($\sim 14\times$) and the differential-drift term by over three orders of magnitude ($\sim 7 \times 10^{3}$). No identity causes the sum to vanish on Gaussian data, proving that Gaussian symmetry cannot remain invariant under radiation reaction.

Physically, these competing terms also explain why the skewness reverses sign over the course of the interaction. At early times, discrete hard-photon emissions kick electrons downward in momentum, immediately forming a low-energy tail below the core and driving $\tilde{\kappa}_{3} < 0$. Once the ensemble broadens and cools, however, two effects reverse this asymmetry: electrons that have cooled to low energy radiate much more weakly ($r A_1\propto r^2$ at low $\chi$) and pile up against a sharp low-energy edge, while electrons in the upper wing undergo stronger stochastic diffusion ($+3\langle (r-\mu)r^{2}A_{2}\rangle_{\phi} > 0$) and form a high-energy straggling tail. In addition, once $\kappa_{3,r} < 0$, the $-6C_{\mathrm{cl}}\mu\kappa_{3,r} > 0$ contribution in the drift covariance opposes further negative skewness. Consequently, $\tilde{\kappa}_{3}$ crosses zero near the variance peak and becomes strongly positive at late times, where asymmetric tail cooling governs the breakdown of symmetric moment closures.

\subsection{Gaussian, Narrow-Beam and Four-Moment Closures}

The exact identities of Sec.~\ref{sec:moments} do not form a closed finite system because they contain averages of non-polynomial emission rates. We therefore compare three predictive scalar closures with the direct kinetic solution. For the plane-wave calculations, the closure variable is $\tilde r=r/r_0$ and all moments use the particle-counting measure. A Gaussian ansatz for that count distribution is not a Gaussian ansatz for the invariant-measure marginal $g$ itself.

Writing $\mu=\langle\tilde r\rangle$, $V=\sigma_{\tilde r}^2$, $R_1(\phi,\tilde r)=\tilde r A_1(\phi,r_0\tilde r)$ and $R_2(\phi,\tilde r)=\tilde r^2 A_2(\phi,r_0\tilde r)$, the first two identities read
\begin{equation}
\mu'=-\langle R_1\rangle,\qquad
V'=-2\,\mathrm{Cov}(\tilde r,R_1)+\langle R_2\rangle.
\end{equation}
The Gaussian closure evaluates these averages on a Gaussian with the evolving $\mu$ and $V$, imposing zero skewness and excess kurtosis. The narrow-beam closure retains only the local terms,
\begin{equation}
\mu'\simeq-R_1(\phi,\mu),\qquad
V'\simeq-2\,\partial_{\tilde r}R_1(\phi,\mu)V+R_2(\phi,\mu).
\end{equation}
The Gaussian comparison uses an unbounded ansatz, with emission rates set to zero on its non-positive branch; it is a comparison model rather than a physically supported distribution at large relative width.

To retain an evolving asymmetry and tail weight, we also evolve the first four count moments and reconstruct a maximum-entropy density at each right-hand-side evaluation. For a closure variable $X$, the reconstruction has the form
\begin{equation}
p_{\mathrm{ME}}(X)\propto
\exp\!\left[\sum_{j=1}^{4}c_j z^j\right],\qquad
z=\frac{X-\langle X\rangle}{\sigma_X},\qquad \max(0,\mu-15\sigma)<X\le \min(X_{\max},\mu+15\sigma).
\label{eq:maxent_closure}
\end{equation}
The multipliers match the instantaneous first four moments. In the plane-wave comparison $X=\tilde r$ and $X_{\max}=1.2$, the upper cutoff of the incoming truncated count law. In the ultrarelativistic energy benchmark below, $X=\gamma$ and the numerical reconstruction uses $X_{\max}=\gamma_0(1+7\sigma_{\gamma,0}/\gamma_0)$. These support choices are part of the closure prescription. A three-moment reconstruction uses the same construction with a cubic exponent: its kurtosis is then implicit in the reconstructed density, rather than constrained to vanish. These longitudinal closures do not close the transverse conditional moments or the full four-momentum hierarchy.

\subsection{Closure Performance in Plane Waves and the Energy Benchmark}

\begin{figure}[tbp]
\centering
\includegraphics[width=\linewidth]{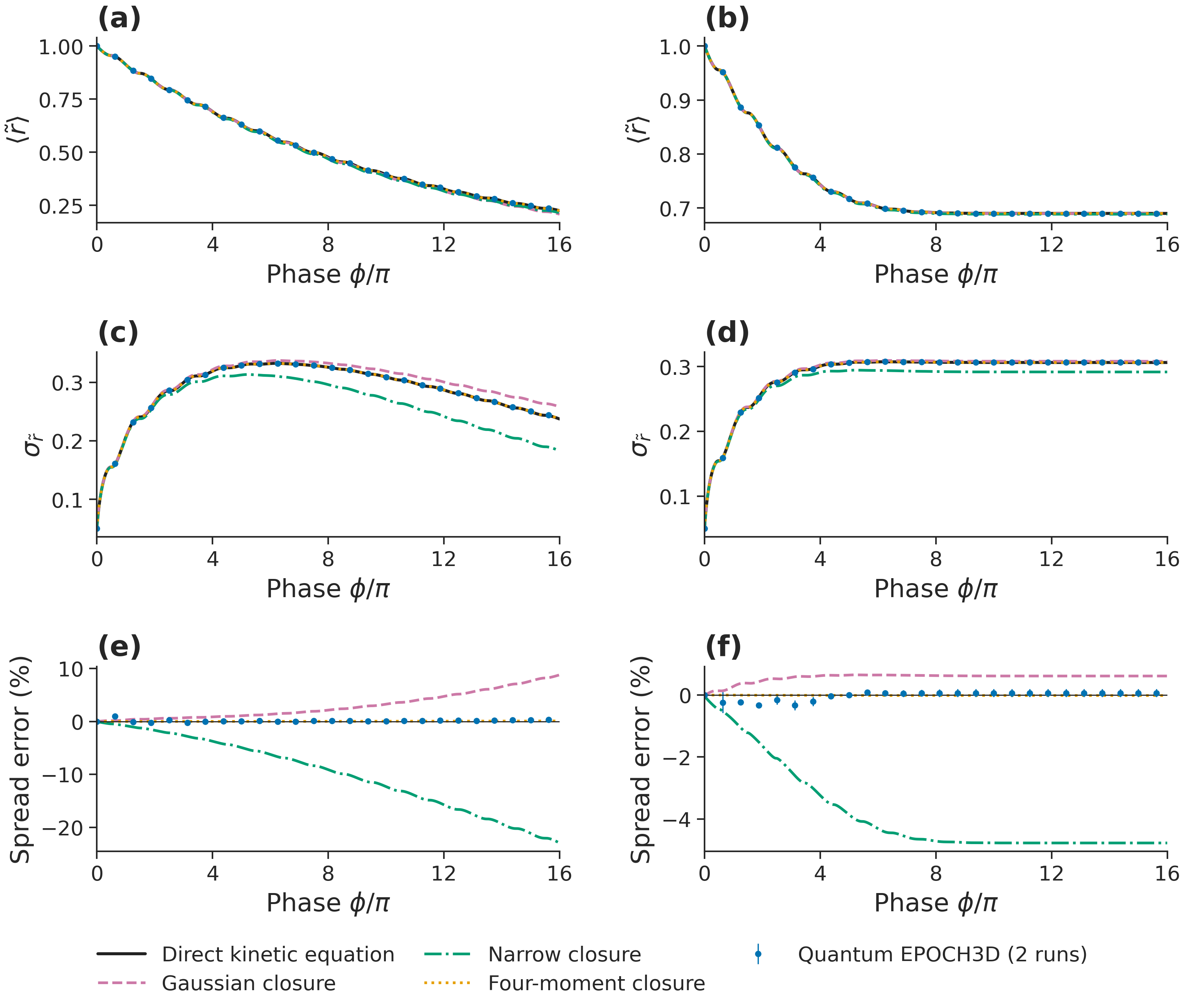}
\caption{Predictive scalar closures for an initially Gaussian count distribution of nominal $5\%$ width in $\tilde r=r/r_0$, truncated to $[0.8,1.2]$, with $a_0=50$, $\gamma_0=50000$ and $\lambda_0=1\,\mu\mathrm m$. Left and right columns correspond to a monochromatic plane wave and the trailing Gaussian vector-potential envelope, respectively. Rows show (a,b)~$\langle\tilde r\rangle$, (c,d)~$\sigma_{\tilde r}$, and (e,f)~$100(\sigma_{\tilde r}/\sigma_{\tilde r}^{\mathrm{kin}}-1)$. For each setup, we did two EPOCH3D simulations with $10^5$-electron each. Their error bars denote one across-run standard error. The deterministic numerical solver solves the unclosed kinetic equation and serves as the reference here. The corresponding shape histories are given in Fig.~\ref{fig:app_plane_shapes}.}
\label{fig:plane_wave_closures}
\end{figure}

Figure~\ref{fig:plane_wave_closures} compares the closures with the direct kinetic solution and EPOCH3D for two linearly polarised plane waves. We use the positive normalised potential $b_y=|e|A_y/(mc)$, with $b_y=a_0\sin\phi$ or $b_y=a_0\exp[-\phi^2/(2\sigma_\phi^2)]\sin\phi$, where $a_0=50$, $\sigma_\phi=10$ and $0\le\phi\le16\pi$. Both initial-value problems begin at $\phi=0$ with zero mechanical transverse momentum. The enveloped wave therefore follows the trailing half of a Gaussian vector-potential envelope, rather than a rising pulse edge. The initial electron count law is Gaussian in $\tilde r$, of standard deviation $0.05$ and truncated to $[0.8,1.2]$.

For the monochromatic wave at $\phi=16\pi$, the Gaussian and narrow closures give spread errors of $+8.79\%$ and $-22.97\%$, respectively, while the four-moment error is $+0.083\%$, all relative to the numerical kinetic solution. The mean is also informative: the Gaussian prediction is $7.41\%$ low, compared with $0.088\%$ low for four moments. In the enveloped wave, where further evolution stops as the field decays, the corresponding spread errors are $+0.613\%$, $-4.77\%$ and $-0.016\%$. The improvement from retaining four moments is therefore substantial in both settings, but is a phenomenological and artificially implemented closure for these incoming laws and waveforms, not an exact finite closure. The skewness and kurtosis histories are retained in Appendix~\ref{app:additional_benchmarks}.

\begin{figure}[tbp]
\centering
\includegraphics[width=\linewidth]{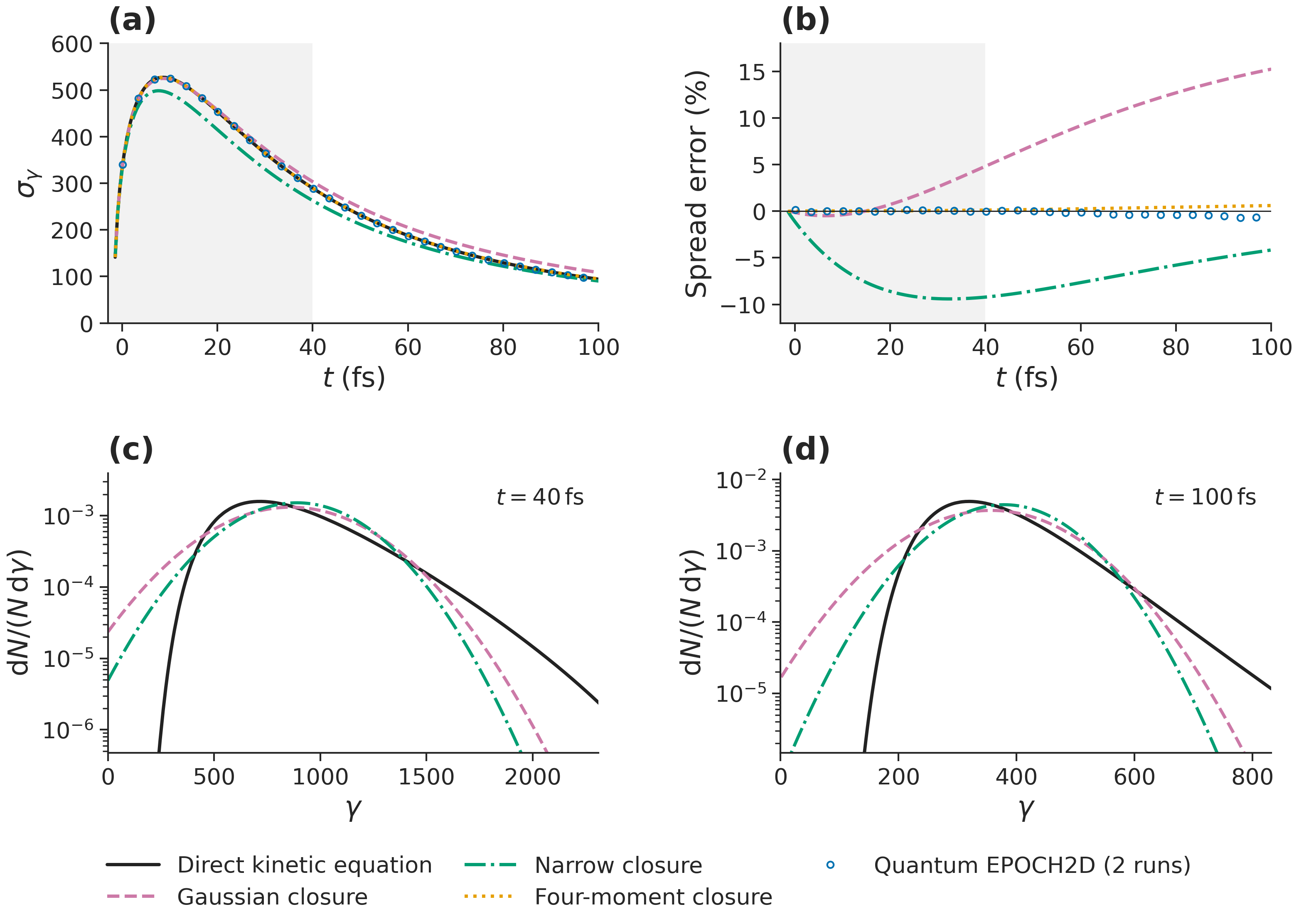}
\caption{Constant-field energy benchmark extending Ridgers \textit{et al.}~\cite{Ridgers2017}: an initially Gaussian $1.5\,\mathrm{GeV}$ beam of $0.17\,\mathrm{GeV}$ full width at half maximum, colliding head-on with a circularly polarised flat-top laser of intensity $10^{21}\,\mathrm{W\,cm}^{-2}$, with $\chi_0\simeq0.272$. Panels show (a)~energy spread, (b)~relative spread error with respect to the deterministic kinetic solution, and (c,d)~normalised energy distributions at $40$ and $100\,\mathrm{fs}$. Four-moment and EPOCH2D comparisons are shown in (a,b); the spectra in (c,d) compare the kinetic solution with Gaussian and narrow reconstructions. The EPOCH2D symbols pool two independent $10^5$-electron runs. Time follows the Ridgers Fig.~3 axis, with fitted onset $t_c=-1.46\,\mathrm{fs}$; shading marks the visible part of that published window. Additional mean/shape histories and the early digitised-spectrum comparison are given in Appendix~\ref{app:additional_benchmarks}.}
\label{fig:energy_closure_benchmark}
\end{figure}

To connect the phase-crossing formulation with the ultrarelativistic energy equations of Sec.~\ref{sec:ur_limit}, we also extend the constant-field benchmark of Ridgers \textit{et al.}~\cite{Ridgers2017}. This comparison evolves the one-dimensional laboratory-time, energy-only pure-recoil master equation at constant effective field parameter $b\simeq2E_0/E_S$, rather than the phase-dependent plane-wave equation with an oscillating linear field. The deterministic energy reference is obtained with the solver described in Appendix~\ref{app:numerics}. Its fitted onset on the published time axis is $t_c=-1.4594\,\mathrm{fs}$, so the elapsed interaction time is $t-t_c$. All energy closures are initialised with the analytic moments of the declared Gaussian law; the kinetic grid represents that law by deterministic quantile projection. Our EPOCH2D simulations provide an independent PIC code comparison within the same ultrarelativistic benchmark setting.

The Gaussian closure follows the initial stochastic broadening, but progressively overestimates the spread during cooling [Fig.~\ref{fig:energy_closure_benchmark}(a,b)]. At $t=100\,\mathrm{fs}$, the deterministic reference gives $\sigma_\gamma=94.10$; the Gaussian and narrow closures differ by $+15.23\%$ and $-4.17\%$, respectively. Retaining three moments reduces the spread error to $+7.94\%$, while four moments reduce it to $+0.60\%$ and recover the mean energy to within $0.05\%$. 

The kinetic distribution develops a sharp low-energy edge and an extended high-energy tail [Fig.~\ref{fig:energy_closure_benchmark}(c,d)]. A Gaussian reconstruction places probability below that edge and underrepresents the upper tail, changing both the stochastic source and differential radiative narrowing. In terms of the energy moments,
\begin{equation}
\frac{\mathrm d\sigma_\gamma^2}{\mathrm dt}=T_+-T_-,\qquad
T_+=\frac{\langle S\rangle}{m^2c^4},\qquad
T_-=\frac{2\langle(\gamma-\langle\gamma\rangle)g(\chi)P_{\mathrm{cl}}\rangle}{mc^2}.
\label{eq:energy_variance_budget}
\end{equation}
A reconstruction supplied with the kinetic skewness gives a more accurate instantaneous variance rate, but an evolved three-moment model does not sustain that skewness correctly. At $100\,\mathrm{fs}$ its predicted skewness is $0.385$, compared with $1.098$ for the kinetic reference and $1.026$ for four moments. The compact, fully deterministic rate and evolution tests in Table~\ref{tab:closure_diagnostics} separate these two statements.


\section{Deterministic Kinetic Benchmarks}
\label{sec:numerics}

We integrate the reduced kinetic equations directly using the fixed-momentum-grid, matrix-exponential method of Appendix~\ref{app:numerics}, and compare their distributions with EPOCH3D. The plane-wave settings are those of Fig.~\ref{fig:plane_wave_closures}: $a_0=50$, $\gamma_0=50000$, $\lambda_0=1\,\mu\mathrm m$, monochromatic or trailing Gaussian vector-potential envelope with $\sigma_\phi=10$, and zero initial mechanical transverse momentum. We use either a cold incoming beam, $\delta(\tilde r-1)$, or a Gaussian count law of standard deviation $5\%$ in $\tilde r$, truncated to $[0.8,1.2]$. Each EPOCH comparison combines two independent $10^5$-electron realisations.

\begin{figure}[tbp]
\centering
\includegraphics[width=\linewidth]{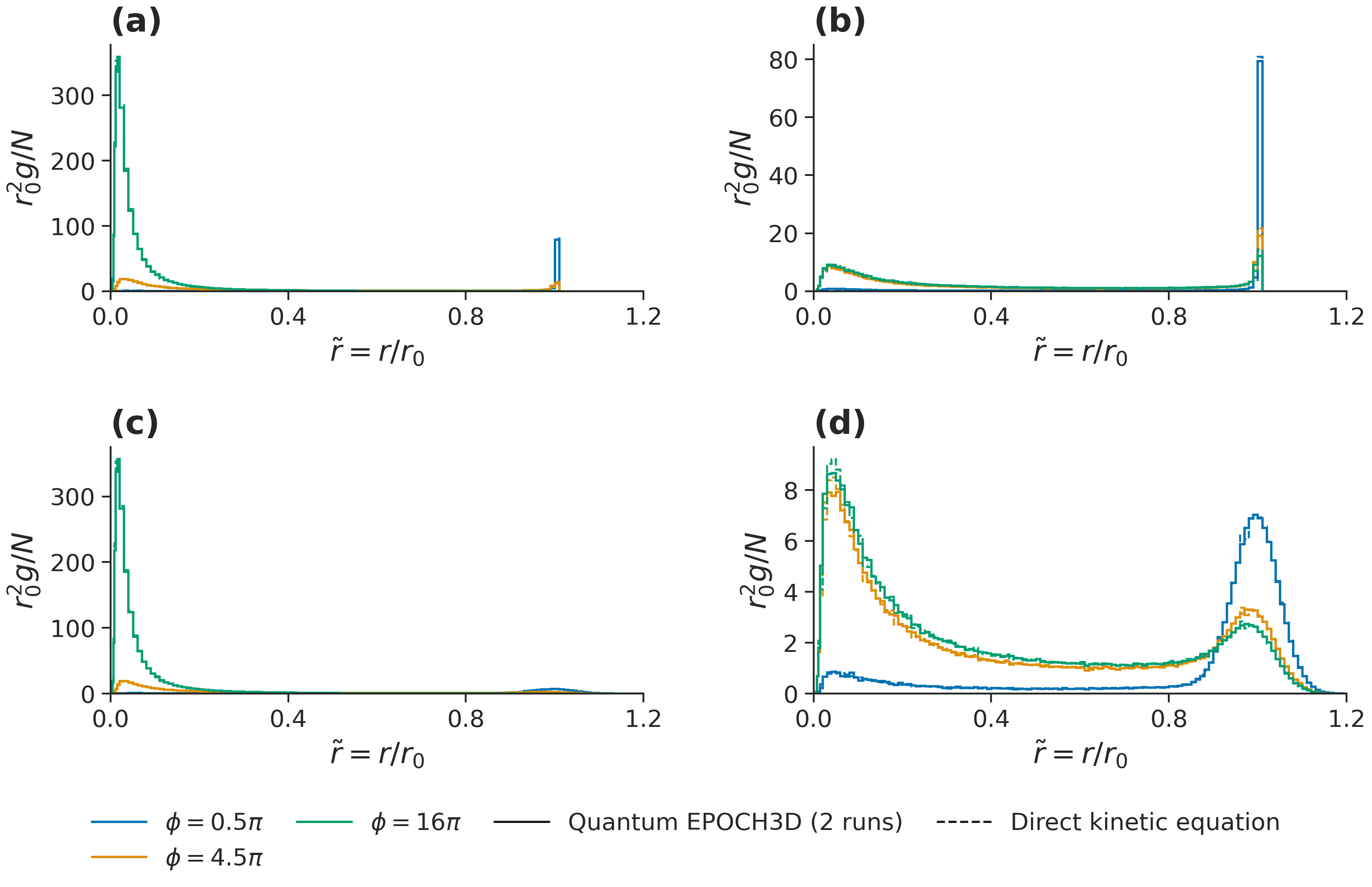}
\caption{Evolution of the longitudinal invariant-measure marginal, plotted as $r_0^2g/N$ against $\tilde r=r/r_0$. Panels show (a)~monochromatic, cold beam; (b)~Gaussian-envelope wave, cold beam; (c)~monochromatic, Gaussian incoming count law; and (d)~Gaussian-envelope wave, Gaussian incoming count law. The parameters and incoming laws are specified in the text. Solid histograms are EPOCH3D and dashed histograms the deterministic kinetic solution, at $\phi=\pi/2$, $4.5\pi$ and $16\pi$. Both retain the non-emitting sector, giving rise to the peaks at the tail. The counting normalisation is $\int\tilde r\,(r_0^2g/N)\,\mathrm d\tilde r=1$.}
\label{fig:g_evolution_a50}
\end{figure}

Figure~\ref{fig:g_evolution_a50} shows the evolving longitudinal distribution for all four configurations. The cold law broadens into a non-Gaussian spectrum, while the initially Gaussian count law also changes shape. In the monochromatic wave, sustained emission transfers most of the count towards smaller $\tilde r$. In the trailing-envelope wave, the loss of field strength arrests further evolution and leaves a pronounced high-$\tilde r$ population. The narrow peak at the tail includes electrons with no emission as well as electrons with sufficiently soft recoil to remain in the same finite bin.

\begin{figure}[tbp]
\centering
\includegraphics[width=\linewidth]{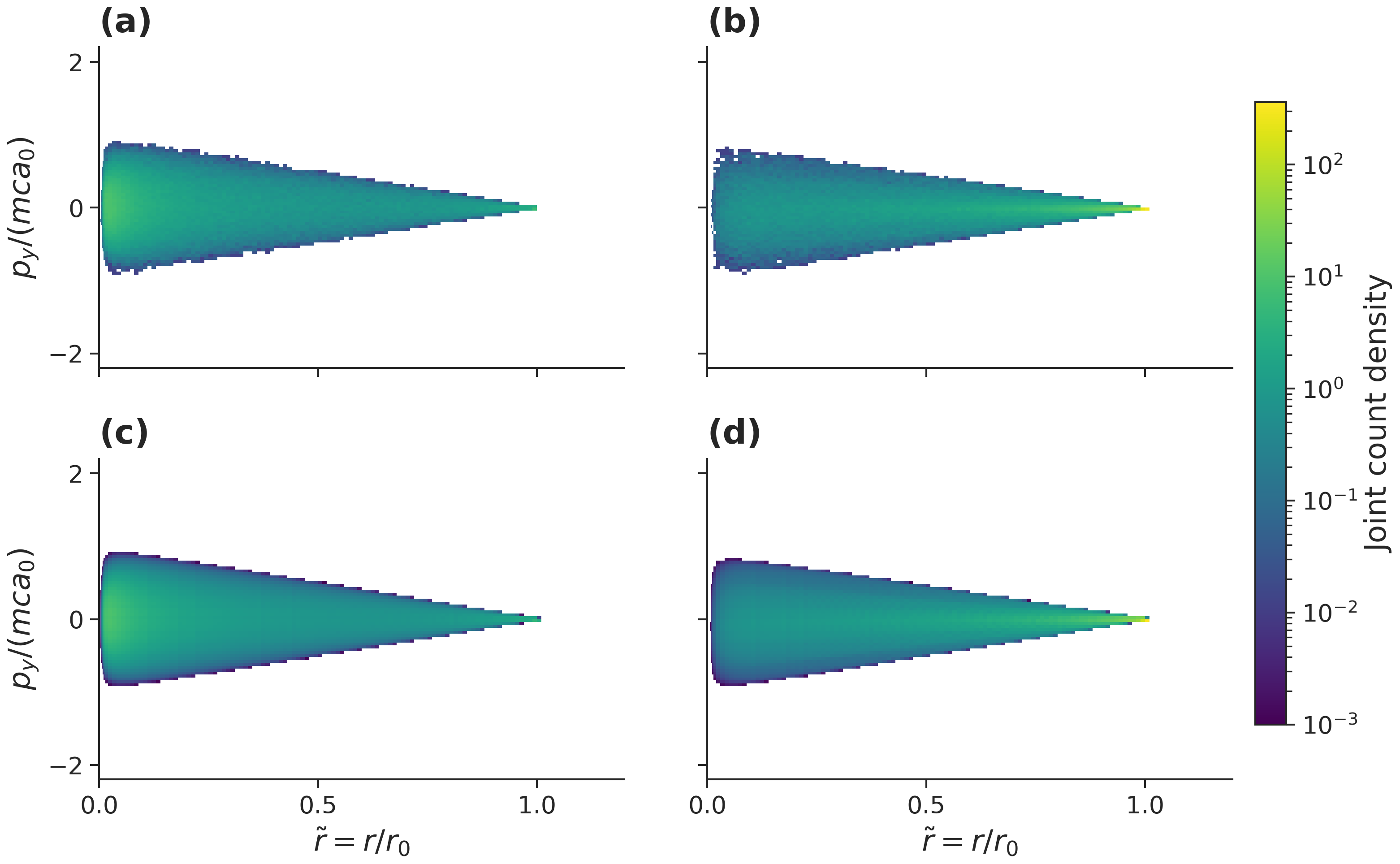}
\caption{Cold-beam joint particle-count density at $\phi=16\pi$. Columns correspond to the monochromatic and trailing Gaussian-envelope plane waves; rows correspond to EPOCH3D and the deterministic solver. Thus (a,b) are EPOCH3D and (c,d) are kinetic solutions. The density is normalised in the plotted coordinates $\tilde r=r/r_0$ and $p_y/(mc a_0)$, and the same logarithmic colour scale is used in all four panels.  Integrating over the transverse coordinate gives $\tilde r$ times the corresponding ordinate in Fig.~\ref{fig:g_evolution_a50}. The complete early/late and finite-width comparisons are shown in Figs.~\ref{fig:app_joint_monochromatic} and~\ref{fig:app_joint_gaussian}.}
\label{fig:joint_plane_wave_comparison}
\end{figure}

The joint distributions in Fig.~\ref{fig:joint_plane_wave_comparison} retain information that the scalar marginal cannot provide. The emitted population occupies a broad region in transverse momentum correlated with the reduced light-front momentum, while the non-emitting population follows the coherent quiver trajectory. For the cold beam, the deterministic survival fractions at $16\pi$ are approximately $6.2\times10^{-4}$ and $0.12$ for the monochromatic and enveloped waves, respectively. The contrast follows from continuing emission in the former and the decay of the field in the latter; the enveloped calculation does not include a preceding rising edge.

The complete phase sequences and Gaussian-beam heatmaps are retained in Appendix~\ref{app:additional_benchmarks}. EPOCH3D and the deterministic solver reproduce the same bulk phase-space structures across these cases. The deterministic reference avoids Monte Carlo sampling noise, while retaining finite momentum-grid, phase-step and emission-quadrature errors.

\section{Conclusion}

Modeling relativistic electron ensembles in ultra-intense laser fields requires a kinetic formulation that preserves Lorentz covariance across the laser phase while resolving the stochastic, non-Gaussian spectral deformation induced by quantum photon recoil. By measuring particle flux across null phase hypersurfaces $\Sigma_{\phi} = \{x^{\mu} \mid k \cdot x = \phi\}$ rather than frame-dependent equal-time slices, spatial degrees of freedom integrate out exactly without requiring spatial homogeneity. This construction yields the light-front reduced distribution functions $g_{\perp}(r, p_{\perp}, \phi)$ and $g(r, \phi)$ together with decoupled 3D and 1D integro-differential kinetic equations that isolate longitudinal radiative cooling from transverse quiver and dispersion dynamics.

Formulating the evolution through dual forward and backward operators, $\mathcal{L}_{\phi}^{+}$ and $\mathcal{L}_{\phi}$, establishes a direct link between the microscopic emission kernel and macroscopic ensemble observables. Because $\mathcal{L}_{\phi}$ acts on observables without a prescribed distribution shape, it yields exact evolution identities for the mean four-momentum, covariance tensor, and arbitrary joint light-front moments, cleanly separating exact kinematic transport from closure approximations. Within this single operator framework, classical Landau--Lifshitz drift, order-matched Fokker--Planck diffusion, laboratory-time energy-moment equations, and a closed lower-triangular hierarchy in $x = r^{1/3}$ at $\chi \gg 1$ all emerge systematically as controlled asymptotic limits.

Applying the backward operator to central moments further clarifies why low-order fluid descriptions break down over extended interaction times: even in the deterministic classical limit, nonlinear radiative cooling breaks Gaussian symmetry immediately, while in the quantum regime discrete third-order recoil drives strong negative skewness at onset before stochastic straggling and low-energy pile-up reverse the skewness to positive at late times. While symmetric two-moment closures capture early stochastic broadening, they underpopulate the rapidly radiating high-energy tail in this late positive-skewness regime and overestimate the asymptotic energy spread. Retaining four moments via a maximum-entropy reconstruction preserves the dynamical coupling between skewness and kurtosis needed to track the tail, reducing late-time spread errors from $15.2\%$ to $0.6\%$ in our benchmark tests.

Finally, transforming to canonical transverse momentum reduces the governing equations to pure jump systems that can be integrated deterministically on logarithmic momentum grids using sparse matrix exponentials. This approach eliminates Monte Carlo sampling noise and resolves fine phase-space features—including conical transverse dispersion and low-density spectral tails—providing a high-precision reference benchmark for strong-field QED particle-in-cell simulations and reduced moment models.

\appendix

\section{Reduction to Ridgers \textit{et al.} (2017) in the Ultrarelativistic Limit}
\label{app:ridgers}

To connect the light-front energy-moment identities of Sec.~\ref{sec:ur_limit} with the laboratory-time formulation of Ridgers \textit{et al.}~\cite{Ridgers2017}, we start directly from the covariant Boltzmann equation~\eqref{eq:covariant_vlasov} divided by $p^{0} = m\gamma$:
\begin{equation}
\frac{\partial f}{\partial t} + \mathbf{v}\cdot\nabla_{\mathbf{x}} f + \mathbf{F}_{L}\cdot\nabla_{\mathbf{p}} f = \frac{\mathcal{C}[f]}{p^{0}} \equiv \mathcal{C}_{t}[f],
\end{equation}
where $\mathbf{v} = \mathbf{p}/p^{0}$ and $\mathbf{F}_{L}$ is the classical Lorentz force. When $\mathcal{C}_{t}[f]$ is integrated against an observable $\psi(\mathbf{p})$ over $\dif^{3}p$, the factor $1/p^{0}$ combines with $\dif^{3}p$ to restore the invariant measure $\dif P = \dif^{3}p/p^{0}$ in the gain integral of Eq.~\eqref{eq:C_gain_loss}, while the prefactor $\frac{k\cdot p}{p^{0}} = \frac{r}{m\gamma} = \omega(1 - v_{x}) = \frac{\dif\phi}{\dif t}$ converts the phase emission rate $W_{\phi}$ into the laboratory-time differential emission rate $W_{t} = \frac{\dif\phi}{\dif t}W_{\phi}$. Defining equal-time ensemble averages with respect to the spatial density measure $\dif N = f(t,\mathbf{x},\mathbf{p})\,\dif^{3}x\,\dif^{3}p$ as $\langle \psi \rangle_{t} \equiv \frac{1}{N}\int \dif^{3}x\,\dif^{3}p\,f(t,\mathbf{x},\mathbf{p})\,\psi(\mathbf{p})$ and integrating over space and momentum (assuming vanishing boundary fluxes) yields the exact equal-time moment evolution equations:
\begin{align}
\frac{\dif\langle \gamma \rangle_{t}}{\dif t} &= \left\langle \frac{\dif\phi}{\dif t}(l_{\gamma} - \Gamma_{\gamma}) \right\rangle_{t}, \\
\frac{\dif\sigma_{\gamma}^{2}}{\dif t} &= 2\,\mathrm{Cov}_{t}\!\left(\gamma, \frac{\dif\phi}{\dif t}l_{\gamma}\right) - 2\,\mathrm{Cov}_{t}\!\left(\gamma, \frac{\dif\phi}{\dif t}\Gamma_{\gamma}\right) + \left\langle \frac{\dif\phi}{\dif t}Q_{\gamma} \right\rangle_{t}.
\end{align}

Two structural distinctions between these equal-$t$ identities and the constant-$\phi$ identities of Sec.~\ref{sec:ur_limit} should be noted. First, Eqs.~(3.3)--(3.4) of Ref.~\cite{Ridgers2017} evaluate only the collisional (radiation-reaction) contribution generated by $\mathcal{C}_{t}[f]$ alone, isolating the pure radiation-reaction rates $\left.\frac{\dif\langle\cdot\rangle_{t}}{\dif t}\right|_{\mathrm{st}}$ by omitting the Lorentz-force work term $\frac{\dif\phi}{\dif t}l_{\gamma} = \frac{e}{mc^{2}}\mathbf{v}_{\perp}\cdot\mathbf{E}_{\perp}$. In a plane wave, $\langle \frac{\dif\phi}{\dif t}l_{\gamma}\rangle_{t}$ is non-zero instantaneously in general, describing reversible quiver energy oscillations of order $a_{0}^{2}/(2\gamma)$ rather than secular radiative energy loss, so its cycle average vanishes. Moreover, on the flat-top plateau of the circularly polarized plane wave simulated in Ref.~\cite{Ridgers2017} ($a_{0} \approx 19 \ll \gamma_{0} \approx 2935$), $|\mathbf{A}_{\perp}(\phi)|^{2}$ is constant so quiver energy oscillations vanish identically ($\mathbf{A}_{\perp}\cdot\mathbf{A}'_{\perp} = 0$), while the recoil-induced transverse momentum spread averages to zero ($\langle \mathbf{p}_{\perp} \rangle_{t} = 0$) by azimuthal symmetry. Second, equal-$t$ averages $\langle \cdot \rangle_{t}$ and constant-$\phi$ averages $\langle \cdot \rangle_{\phi}$ [Eq.~\eqref{eq:ensemble_average}] do not coincide in general because the flux weight $\frac{\dif\phi}{\dif t} = \omega(1 - v_{x})$ varies from particle to particle and $\phi = \omega(t - x)$ varies across a finite longitudinal bunch length. In the strongly counter-propagating ultrarelativistic limit ($\gamma \gg 1$, $|p_{\perp}| \ll |p^{x}|$, $p^{x} < 0$), however, $v_{x} = -1 + \mathcal{O}(\gamma^{-2})$, so $\frac{\dif\phi}{\dif t} = 2\omega[1 + \mathcal{O}(\gamma^{-2})]$ becomes uniform across the entire ensemble. For a bunch shorter than the laser wavelength, or in a constant-amplitude circularly polarized flat-top wave where the field magnitude is independent of $\phi$, the equal-$t$ and constant-$\phi$ ensembles coincide up to $\mathcal{O}(\gamma^{-2})$ corrections.

We now take the strongly counter-propagating ultrarelativistic limit, in which $\gamma \gg 1$ and the electron momentum is directed predominantly opposite to the laser wavevector ($p^{x} < 0$, $|p_{\perp}| \ll |p^{x}|$). In this regime, $r = \omega(p^{0} - p^{x}) \simeq 2\omega m\gamma$ and $d\phi/dt = r/(m\gamma) \simeq 2\omega$. The mass-shell recoil correction in $\Delta\gamma = -\eta\gamma + (m\omega/r)\beta(\eta)$ is suppressed by $\mathcal{O}(\gamma^{-2})$:
\begin{equation}
\frac{(m\omega/r)\beta(\eta)}{\eta\gamma} = \frac{m\omega}{r\gamma}\frac{1+s}{2s} \simeq \frac{1+s}{4s\gamma^{2}} \ll 1,
\end{equation}
so $\Delta\gamma \simeq -\eta\gamma$ and the emitted photon energy is $\epsilon_{\gamma} \simeq \eta m\gamma$.

Writing the phase emission rate [Eq.~\eqref{eq:W_phi_rate}] as $W_{\phi} = \frac{\alpha m^{2}}{\sqrt{3}\pi r}\mathcal{R}_{\chi}(\eta)$ with spectral kernel
\begin{equation}
\mathcal{R}_{\chi}(\eta) \equiv \left(s + \frac{1}{s}\right)K_{2/3}(y) - \int_{y}^{\infty} K_{1/3}(z)\,dz, \qquad y = \frac{2\eta}{3\chi s}, \qquad s = 1-\eta,
\end{equation}
the laboratory-time rate becomes $W_{t} = \frac{r}{m\gamma}W_{\phi} = \frac{\alpha m}{\sqrt{3}\pi\gamma}\mathcal{R}_{\chi}(\eta)$. Defining the radiated power $P_{\mathrm{rad}}$ and the stochastic diffusion source $S$ as
\begin{align}
P_{\mathrm{rad}} &\equiv \int_{0}^{1} d\eta\, (\eta m\gamma) W_{t} = \frac{\alpha m^{2}}{\sqrt{3}\pi}\int_{0}^{1} d\eta\, \eta \mathcal{R}_{\chi}(\eta), \\
S &\equiv \int_{0}^{1} d\eta\, (\eta m\gamma)^{2} W_{t} = \frac{\alpha m^{3}\gamma}{\sqrt{3}\pi}\int_{0}^{1} d\eta\, \eta^{2} \mathcal{R}_{\chi}(\eta),
\end{align}
we introduce the standard quantum Gaunt factors
\begin{equation}
g(\chi) \equiv \frac{\sqrt{3}}{2\pi\chi^{2}}\int_{0}^{1} d\eta\, \eta \mathcal{R}_{\chi}(\eta), \qquad
g_{2}(\chi) \equiv \frac{24}{55\pi\chi^{3}}\int_{0}^{1} d\eta\, \eta^{2} \mathcal{R}_{\chi}(\eta)
\end{equation}
(note that here $g(\chi)$ denotes the Gaunt factor rather than the longitudinal distribution function of Eq.~\eqref{eq:g_1d_def}). With these definitions, $P_{\mathrm{rad}} = g(\chi)P_{\mathrm{cl}}$ and $S = \frac{55\alpha m^{3}}{24\sqrt{3}\,b_{R}}\chi^{4}g_{2}(\chi)$, where $P_{\mathrm{cl}} = \frac{2\alpha m^{2}}{3}\chi^{2}$ and $b_{R} \equiv \chi/\gamma$.

To verify exact agreement with the conventions of Ref.~\cite{Ridgers2017}, note that their emission kernel $F_{R}(\eta_{R}, \chi_{\gamma})$ is parametrized by the electron parameter $\eta_{R} = \chi$ and photon parameter $\chi_{\gamma} = \eta\chi/2$ (so $d\chi_{\gamma} = \frac{\chi}{2}d\eta$). Using the Bessel identity $2K_{2/3}(y) - \int_{y}^{\infty} K_{1/3}(z)\,dz = \int_{y}^{\infty} K_{5/3}(z)\,dz$, their kernel maps to $F_{R}(\chi, \eta\chi/2) = \frac{2\eta}{3\chi}\mathcal{R}_{\chi}(\eta)$, so their Eqs.~(2.4) and (3.6) transform directly into
\begin{align}
\frac{3\sqrt{3}}{2\pi\eta_{R}^{2}}\int_{0}^{\eta_{R}/2} F_{R}\,d\chi_{\gamma} &\longrightarrow \frac{\sqrt{3}}{2\pi\chi^{2}}\int_{0}^{1} \eta \mathcal{R}_{\chi}(\eta)\,d\eta \equiv g(\chi), \\
\frac{144}{55\pi\eta_{R}^{4}}\int_{0}^{\eta_{R}/2} \chi_{\gamma} F_{R}\,d\chi_{\gamma} &\longrightarrow \frac{24}{55\pi\chi^{3}}\int_{0}^{1} \eta^{2} \mathcal{R}_{\chi}(\eta)\,d\eta \equiv g_{2}(\chi).
\end{align}
Restoring $\hbar$ and $c$ via the reduced Compton wavelength $\lambda_{C} = \hbar/(mc)$ recovers $P_{\mathrm{cl}} = \frac{2\alpha c}{3\lambda_{C}}mc^{2}\chi^{2}$ [Eq.~(2.2) of Ref.~\cite{Ridgers2017}] and $S = \frac{55\alpha c}{24\sqrt{3}\lambda_{C}b_{R}}m^{2}c^{4}\chi^{4}g_{2}(\chi)$ [Eq.~(3.5) of Ref.~\cite{Ridgers2017}].

Finally, neglecting the $\mathcal{O}(\gamma^{-2})$ mass-shell recoil terms $(m\omega/r)B$, $C_{1}$, and $C_{2}$ in $\Gamma_{\gamma}$ and $Q_{\gamma}$ gives
\begin{align}
\frac{d\phi}{dt}\Gamma_{\gamma} &\simeq \frac{r}{m}A_{1} = \frac{\alpha m}{\sqrt{3}\pi}\int_{0}^{1} d\eta\, \eta \mathcal{R}_{\chi}(\eta) = \frac{P_{\mathrm{rad}}}{m} = \frac{g(\chi)P_{\mathrm{cl}}}{mc^{2}}, \\
\frac{d\phi}{dt}Q_{\gamma} &\simeq \frac{d\phi}{dt}\gamma^{2}A_{2} = \frac{S}{m^{2}c^{4}},
\end{align}
and hence
\begin{equation}
\left.\frac{d\langle \gamma \rangle_{t}}{dt}\right|_{\mathrm{st}} = -\frac{\langle g(\chi)P_{\mathrm{cl}} \rangle_{t}}{mc^{2}}, \qquad
\left.\frac{d\sigma_{\gamma}^{2}}{dt}\right|_{\mathrm{st}} = -\frac{2\langle \delta\gamma\, g(\chi)P_{\mathrm{cl}} \rangle_{t}}{mc^{2}} + \frac{\langle S \rangle_{t}}{m^{2}c^{4}},
\end{equation}
which are Eqs.~(3.3)/(B13) and (3.4) of Ridgers \textit{et al.}~\cite{Ridgers2017}.

Two caveats follow from this derivation. First, the general mean and variance identities above require no closure; the narrow-Gaussian approximation of Ref.~\cite{Ridgers2017} is a separate closure step. Second, while the additional $(m\omega/r)B$, $C_{1}$, and $C_{2}$ terms retained in Sec.~\ref{sec:ur_limit} follow exactly from the light-front collinear recoil map, interpreting them as systematically improved finite-$\gamma$ QED predictions would also require controlling angular photon-emission effects omitted in that kernel; moreover, the counter-propagating reduction $r \simeq 2\omega m\gamma$ requires the electron to remain strongly directed against the wave rather than merely satisfying $\gamma \gg 1$.

At the distribution level, identifying $r \simeq 2\omega m\gamma$ and $t = \phi/(2\omega)$ maps the particle count density $n_{r}(r,\phi)\,\dif r = r g(r,\phi)\,\dif r$ of Eq.~\eqref{eq:g_1d_governing} directly onto the laboratory-frame energy distribution $f_{\gamma}(\gamma, t)\,\dif\gamma$ evolved in the constant-field benchmark of Sec.~\ref{sec:closures}.

\section{Deterministic Numerical Integration of the Reduced Kinetic Equations}
\label{app:numerics}

Although the moment hierarchy does not close for general $\chi$ and
arbitrary waveforms $a_{\perp}(\phi)$, the reduced kinetic
equations~\eqref{eq:g_perp_governing} and~\eqref{eq:g_1d_governing}
can be integrated deterministically on a fixed momentum grid without
Monte Carlo sampling noise or distribution-shape assumptions. We
outline the algorithm for a linearly polarised wave
$A_{\perp}(\phi)=A_y(\phi)\hat{\mathbf y}$ with $p_z=0$, which
collinear photon recoil preserves.

\subsection{Canonical Transverse Momentum Transformation}

Between photon emissions, an electron conserves its light-front
longitudinal momentum $r=k\cdot p$ while its transverse momentum obeys
$\dif p_y/\dif\phi=-eA_y'(\phi)$. The canonical transverse momentum
\begin{equation}
\Pi_y \equiv p_y+eA_y(\phi)
\end{equation}
is therefore an exact invariant of the collisionless motion.

For the in-plane problem, we integrate over the suppressed momentum
component $p_z$ and define
\begin{equation}
G(r,\Pi_y,\phi)
\equiv
\int_{-\infty}^{\infty}\dif p_z\,
g_\perp\!\left(r,\Pi_y-eA_y(\phi),p_z,\phi\right).
\end{equation}
Consequently,
\begin{equation}
g(r,\phi)
=
\int_{-\infty}^{\infty}\dif\Pi_y\,G(r,\Pi_y,\phi),
\qquad
N
=
\int_0^\infty\dif r
\int_{-\infty}^{\infty}\dif\Pi_y\,rG(r,\Pi_y,\phi).
\end{equation}

Rewriting the distribution in the coordinates $(r,\Pi_y)$ removes
the classical Lorentz advection term. Because a collinear emission
with photon fraction $\eta$ ($s=1-\eta$) maps
$(r,p_y)\mapsto(sr,sp_y)$, it transforms
\begin{equation}
(r,\Pi_y)
\mapsto
\left(sr,s\Pi_y+\eta eA_y(\phi)\right).
\end{equation}
Integrating Eq.~\eqref{eq:g_perp_governing} over $p_z$ supplies a
factor $s$ in the gain term, reducing its prefactor from $s^{-4}$
to $s^{-3}$. The resulting pure jump equation is
\begin{equation}
\begin{split}
\frac{\partial G(r,\Pi_y,\phi)}{\partial\phi}
={}&
\int_0^1\dif\eta\,
\bigg[
\frac{W_\phi(\phi,r/s,\eta)}{s^3}
G\!\left(
\frac{r}{s},
\frac{\Pi_y-\eta eA_y(\phi)}{s},
\phi
\right)
\\
&\hspace{3em}
-
W_\phi(\phi,r,\eta)G(r,\Pi_y,\phi)
\bigg].
\end{split}
\end{equation}
The longitudinal equation~\eqref{eq:g_1d_governing} contains no
Lorentz advection term and requires no coordinate transformation.

\subsection{Grid Discretisation and Matrix-Exponential Stepping}

We discretise the computational domain using a logarithmically
spaced grid in $r\in[r_{\min},r_{\max}]$ and a uniformly spaced
grid in $\Pi_y$, storing the integrated probability within each
cell $j$:
\begin{equation}
\begin{aligned}
P_j(\phi)
&=
\frac{1}{N}
\int_{\mathrm{cell}\,j}
r\,G(r,\Pi_y,\phi)\,\dif r\,\dif\Pi_y,
\\
P_j(\phi)
&=
\frac{1}{N}
\int_{\mathrm{cell}\,j}
r\,g(r,\phi)\,\dif r
\qquad \text{in the longitudinal calculation}.
\end{aligned}
\end{equation}
The emission integral over $\eta\in(0,1)$ is evaluated via a
quadrature rule with nodes $\{\eta_q\}$ and weights $\{\omega_q\}$:
\begin{equation}
\int_0^1\dif\eta\,
W_\phi(\phi,r,\eta)[\cdots]
\simeq
\sum_q\omega_q W_\phi(\phi,r,\eta_q)[\cdots].
\end{equation}
This reduces the kinetic equation to a sparse linear system of
ordinary differential equations,
\begin{equation}
\frac{\dif\mathbf P}{\dif\phi}
=
K(\phi)\mathbf P.
\end{equation}

The transition matrix $K(\phi)$ is assembled as follows. For each
grid cell $j$ at $(r_j,\Pi_{y,j})$ and each quadrature node
$\eta_q$, with $s_q=1-\eta_q$, the post-emission state lands at
\begin{equation}
\left(
s_qr_j,\,
s_q\Pi_{y,j}+\eta_q eA_y(\phi)
\right),
\end{equation}
which generally falls between grid nodes. The outgoing transition
rate $\omega_q W_\phi(\phi,r_j,\eta_q)$ is distributed among the
four surrounding grid cells using bilinear weights chosen so that
the shares sum to unity and reproduce the landing coordinates.
The diagonal entry subtracts the total emission rate
$\sum_q\omega_q W_\phi(\phi,r_j,\eta_q)$ from cell $j$, with any
probability deposited back into that cell included in the gain.
Probability landing below $r_{\min}$ is accumulated in an
absorbing low-$r$ boundary bin, so that total probability,
including this bin, is conserved to numerical precision.

Over a phase step $\Delta\phi$, $K(\phi)$ is evaluated at the
midpoint $\phi+\Delta\phi/2$, and the state vector is advanced via
the matrix exponential:
\begin{equation}
\mathbf P(\phi+\Delta\phi)
=
\exp\!\left[
\Delta\phi\,
K\!\left(\phi+\frac{\Delta\phi}{2}\right)
\right]\mathbf P(\phi).
\end{equation}
The matrix exponential is applied directly to the state vector without forming a dense matrix~\cite{AlMohyHigham2011}.

For the frozen discretised generator, the matrix exponential represents the Markov transition semigroup and accounts for arbitrary numbers of sequential emissions within a single step. Its exact action preserves non-negativity and total probability; the numerical implementation preserves these properties up to its evaluation tolerance. Midpoint freezing introduces a phase-stepping error and is second-order accurate for a sufficiently smooth generator.

For the resolved grid, ensemble averages at phase $\phi$ are
evaluated as
\begin{equation}
\langle\psi\rangle_\phi
\simeq
\sum_j P_j(\phi)\,
\psi\!\left(
r_j,\Pi_{y,j}-eA_y(\phi)
\right).
\end{equation}
This expression applies directly when the probability accumulated
in the unresolved boundary bin is negligible for the observable
of interest. Conservation of its particle count alone does not
determine its momentum moments.

\subsection{Accuracy and Validation}

Bilinear sharing reproduces the first coordinate moments of each
deposited jump, but introduces artificial numerical diffusion.
This effect is particularly important when individual photon
recoils are narrower than the radial grid spacing, as can occur
at $\chi\ll1$. Exact deposition of a jump's mean coordinates does
not imply an exact subsequent mean trajectory, because the
emission rates depend on the evolving particle momentum.

Accuracy is assessed by comparing calculations with refined
momentum grids, phase steps and photon-quadrature orders.
Probability conservation provides a structural check, while
convergence of moments and distributions must be assessed
separately. In particular, low-density spectral features can
remain sensitive to the momentum projection and photon
quadrature even when integrated moments have converged.

For the constant-field energy-only benchmark of
Sec.~\ref{sec:closures}, the energy distribution is discretised
on $2500$ logarithmic points in $\gamma$. In this case the
generator is time-independent, and the discretised solution at
time $t$ is obtained in a single matrix-exponential evaluation,
\begin{equation}
\mathbf P_\gamma(t)
=
\exp\!\left[(t-t_0)K_\gamma\right]
\mathbf P_\gamma(t_0).
\end{equation}
The deterministic solution agrees with an independent Monte
Carlo calculation of $10^6$ electrons to within $0.07\%$ in
mean energy and $0.4\%$ in energy spread up to $t=100\,\mathrm{fs}$.
These comparisons quantify agreement for that benchmark rather
than establishing the same error bound for all waveforms,
initial distributions or observables.

\section{Additional Distribution and Closure Benchmarks}
\label{app:additional_benchmarks}

The main figures retain one comparison for each principal observable. This appendix gives the additional shape histories, the early published-spectrum comparison, the complete joint-distribution sequences and a compact closure diagnostic.

\subsection{Numerical Settings and Distribution Measures}

The scalar plane-wave reference uses $4977$ longitudinal nodes, $192$ photon-quadrature nodes and a maximum phase step $\pi/128$. The joint calculations use a $2145\times769$ grid in light-front and canonical transverse momentum. The $\phi=\pi/2$ snapshot uses $2048$ recoil nodes and step $\pi/2048$; continuation to $4.5\pi$ uses $1024$ recoil nodes and step $\pi/512$. The $16\pi$ snapshot comes from a separate refined calculation with $256$ recoil nodes and step $\pi/128$. These are different integration resolutions at different phases; uniform-in-time pointwise convergence is not implied.

The EPOCH3D cases use $10560\times4\times4$ spatial cells, $160$ longitudinal cells per wavelength, transverse spacing $\lambda_0/20$, and Courant multiplier $0.9$. The prescribed plane wave drives test particles without collective-field feedback. Quantum recoil uses the spin-averaged quantile emission sampler; emitted photons are not retained as particles and pair production is off. Each case has two independent $10^5$-electron realisations, with the complete initial cohorts retained in the phase-crossing diagnostics. These runs test primary-electron radiation reaction in a plane wave, not a focused-beam interaction or a QED cascade.

Let $y=p_y/(mc a_0)$ and define the normalised joint count density $n(\tilde r,y,\phi)$ by
\begin{equation}
\frac{\mathrm dN}{N}=n(\tilde r,y,\phi)\,\mathrm d\tilde r\,\mathrm dy.
\end{equation}
After integrating over $p_z$, $n$ contains the factor $r$ from the counting measure and the coordinate Jacobians. Its marginal obeys
\begin{equation}
\int n(\tilde r,y,\phi)\,\mathrm dy
=\tilde r\,\frac{r_0^2 g(r_0\tilde r,\phi)}{N}.
\end{equation}
This distinction separates the unit-area heatmap density from the weighted longitudinal marginal in Fig.~\ref{fig:g_evolution_a50}. All histograms include survival contributions on their common finite bins, without smoothing or shifting the bin edges. In the early cold monochromatic solution, the thin support-boundary row also retains a finite-grid contribution from emitted electrons. Bulk agreement and probability conservation do not establish pointwise convergence of that row.

\subsection{Additional Shape and Energy Histories}

\begin{figure}[tbp]
\centering
\includegraphics[width=\linewidth]{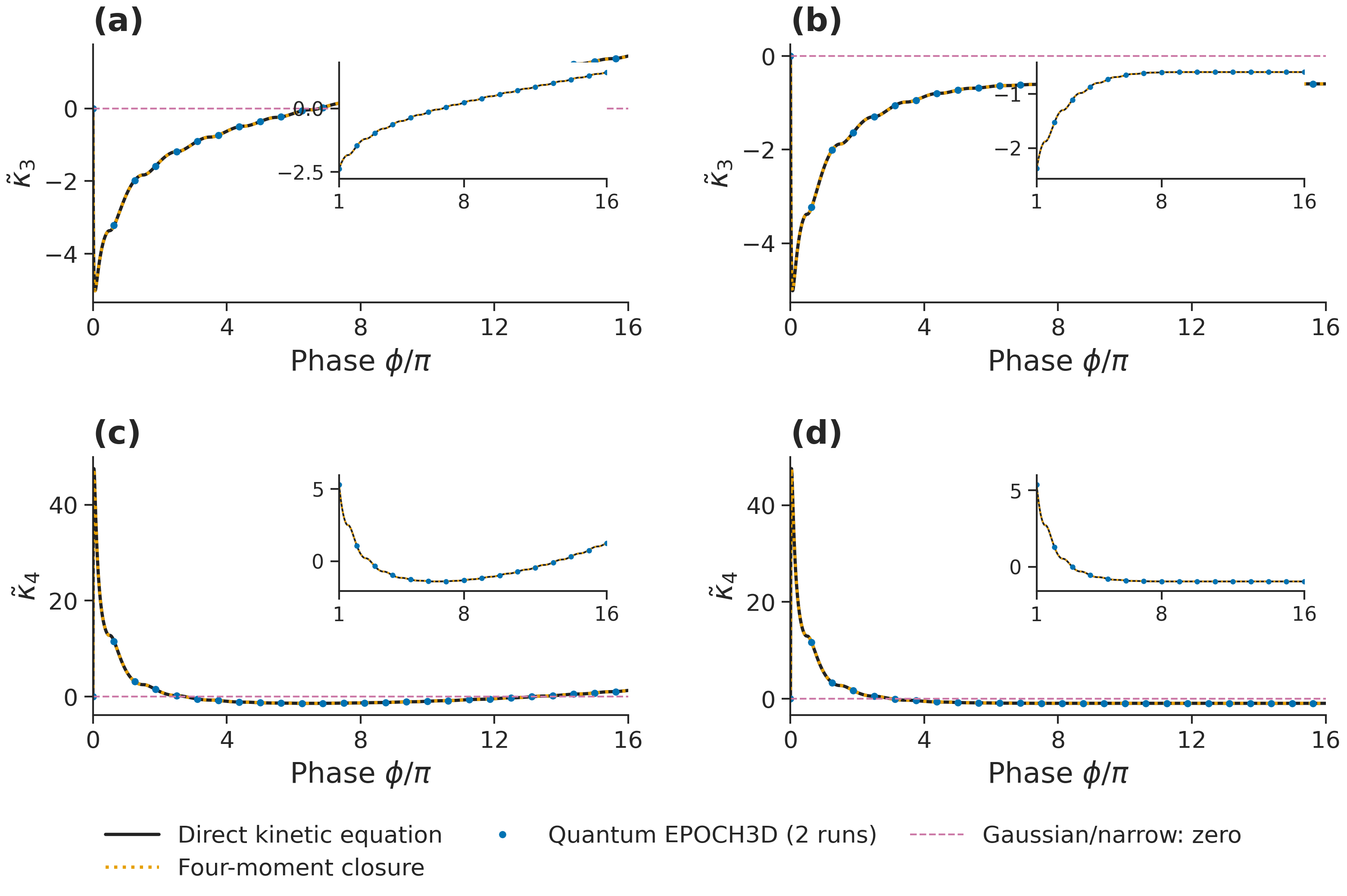}
\caption{Shape histories supplementing Fig.~\ref{fig:plane_wave_closures}. Columns correspond to monochromatic and trailing Gaussian-envelope plane waves; rows show (a,b)~skewness and (c,d)~excess kurtosis of $\tilde r$. The kinetic, four-moment and EPOCH3D results are shown; the Gaussian and narrow reconstructions fix both statistics to zero. Insets resolve $\phi/\pi\ge1$. All moments use the same incoming count law and phase-crossing average as the main comparison.}
\label{fig:app_plane_shapes}
\end{figure}

\begin{figure}[tbp]
\centering
\includegraphics[width=\linewidth]{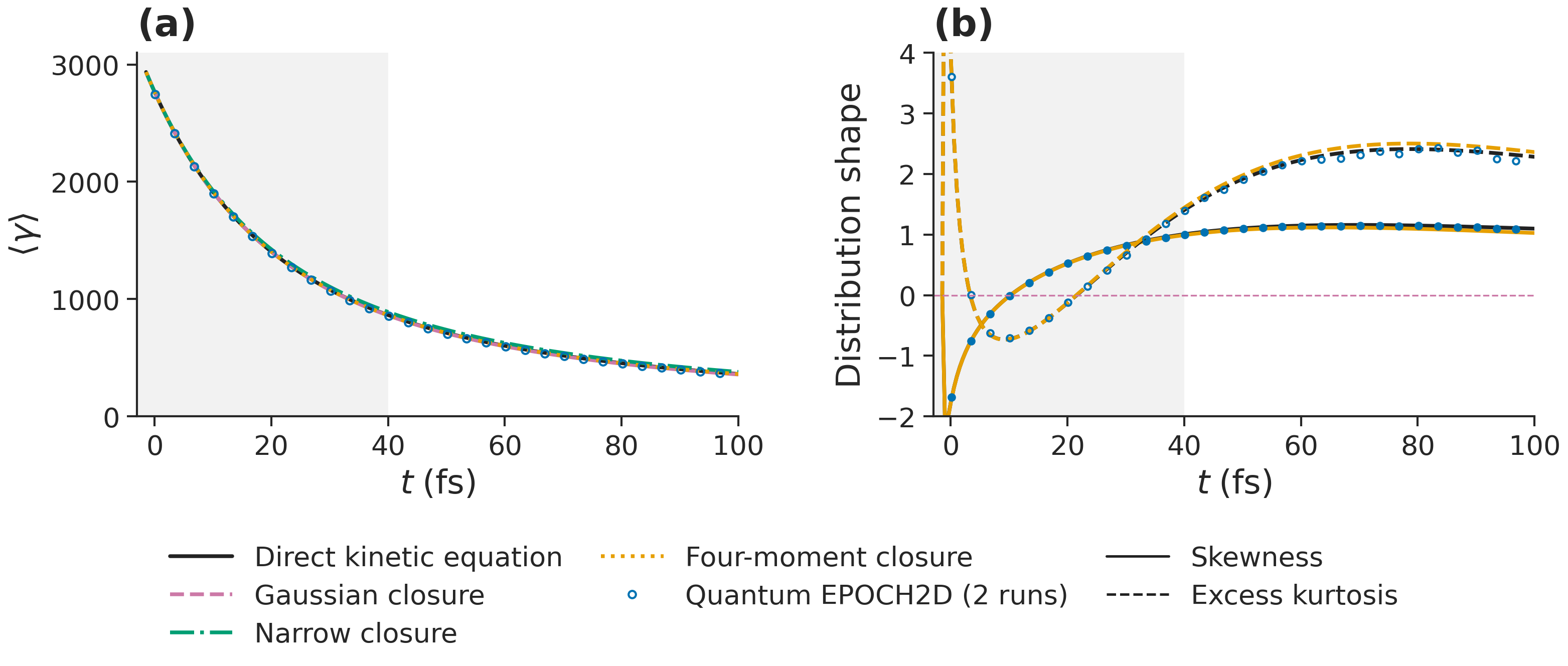}
\caption{Additional moments for the constant-field case of Fig.~\ref{fig:energy_closure_benchmark}: (a)~mean energy and (b)~skewness and excess kurtosis. In (b), solid and dashed curves denote skewness and excess kurtosis; the Gaussian and narrow reconstructions set both to zero. The symbols are our EPOCH2D results. Time and shading have the same meaning as in the main figure.}
\label{fig:app_energy_moments}
\end{figure}

Figure~\ref{fig:app_plane_shapes} shows that the four-moment model evolves the asymmetry and tail weight instead of constraining them to zero. The additional energy histories in Fig.~\ref{fig:app_energy_moments} support the same interpretation in the ultrarelativistic benchmark. At $100\,\mathrm{fs}$ the four-moment mean-energy error is $-0.048\%$, compared with $-1.21\%$ for the Gaussian closure. Agreement of these moments is not a claim that the maximum-entropy reconstruction gives the full kinetic spectrum.

\clearpage
\subsection{Common-Time Instantaneous and Evolved Closure Tests}

Let $\mathcal R[f_\gamma]$ denote the variance-rate functional obtained by averaging the right-hand side of Eq.~\eqref{eq:energy_variance_budget} on $f_\gamma$. At each requested time, the instantaneous reconstruction matches the deterministic kinetic mean and variance, together with its skewness for three moments or skewness and kurtosis for four moments. Its rate error is
\begin{equation}
\epsilon_{\mathcal R}=100\left(\frac{\mathcal R[f_{\mathrm{rec}}]}{\mathcal R[f_{\mathrm{kin}}]}-1\right).
\end{equation}
Both reference and reconstructed rates use the same first- and second-recoil functions. The reference is averaged directly on the deterministic nodal masses, not inferred from a Monte Carlo budget. The evolved test instead integrates each predictive closure from the analytic initial Gaussian moments and compares its spread. Both tests use exactly $20$ and $100\,\mathrm{fs}$. The implementation uses $\eta=b\gamma$; its constant conversion factor cancels from the relative rate error.

\begin{table}[tbp]
\caption{Common-time closure diagnostics for the constant-field energy benchmark. Rate errors compare instantaneous reconstructions supplied with deterministic kinetic moments; spread errors compare independently evolved closures. All values are percentages, evaluated at exactly the column times. The reference rate is averaged on the deterministic nodal distribution. Negative rate errors here mean reduced magnitude of the net negative variance rate.}
\begin{ruledtabular}
\begin{tabular}{lrrrr}
& \multicolumn{2}{c}{Rate error (\%)} & \multicolumn{2}{c}{Spread error (\%)}\\
Closure & $20\,\mathrm{fs}$ & $100\,\mathrm{fs}$ & $20\,\mathrm{fs}$ & $100\,\mathrm{fs}$\\
\hline
Gaussian & $-9.04$ & $-12.01$ & $+0.71$ & $+15.23$\\
Three moments & $-1.47$ & $-3.02$ & $+0.53$ & $+7.94$\\
Four moments & $-0.04$ & $-0.03$ & $+0.04$ & $+0.60$\\
\end{tabular}
\end{ruledtabular}
\label{tab:closure_diagnostics}
\end{table}

The table separates an accurate instantaneous reconstruction from an accurate predictive evolution. The three-moment closure retains only part of the spread improvement, whereas four moments sustain the asymmetry more accurately; the corresponding skewness values are discussed in the main text. These are numerical closure comparisons, not an exact finite-moment reduction.

\clearpage
\subsection{Early Spectrum and Full Joint-Distribution Sequences}

\begin{figure}[htbp]
\centering
\includegraphics[width=\linewidth]{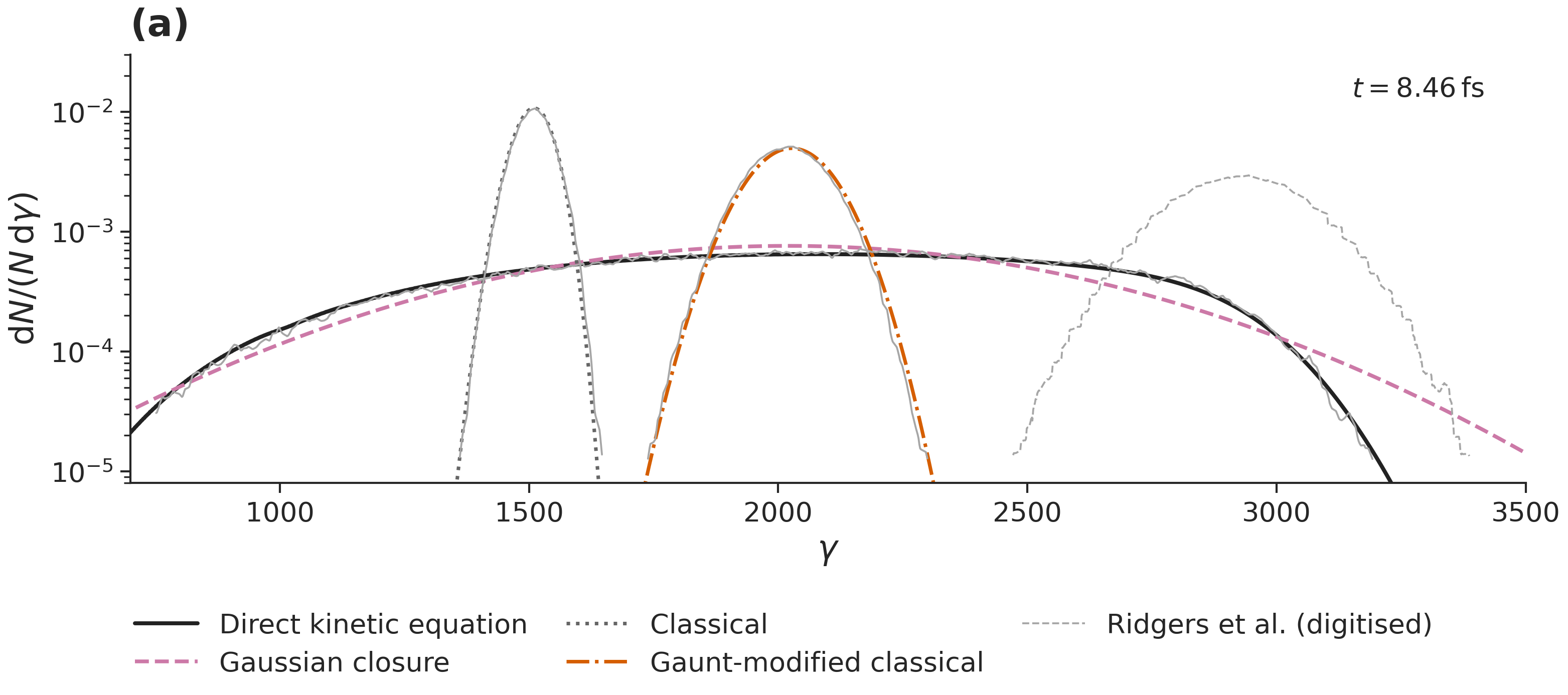}
\caption{Early-spectrum validation for the constant-field energy benchmark. The grey curves are the initial, classical, modified-classical and stochastic spectra digitised from Fig.~2 of Ridgers \textit{et al.}~\cite{Ridgers2017}, normalised by the area of the initial spectrum. The coloured/black curves are our corresponding kinetic, Gaussian, classical and Gaunt-modified classical calculations. The comparison time is $t=8.46\,\mathrm{fs}$ on the plotted axis, or $9.92\,\mathrm{fs}$ after fitted onset. These grey spectra are the published EPOCH results, distinct from our EPOCH2D moment symbols in Fig.~\ref{fig:energy_closure_benchmark}.}
\label{fig:app_early_spectrum}
\end{figure}

\begin{figure}[htbp]
\centering
\includegraphics[width=\linewidth]{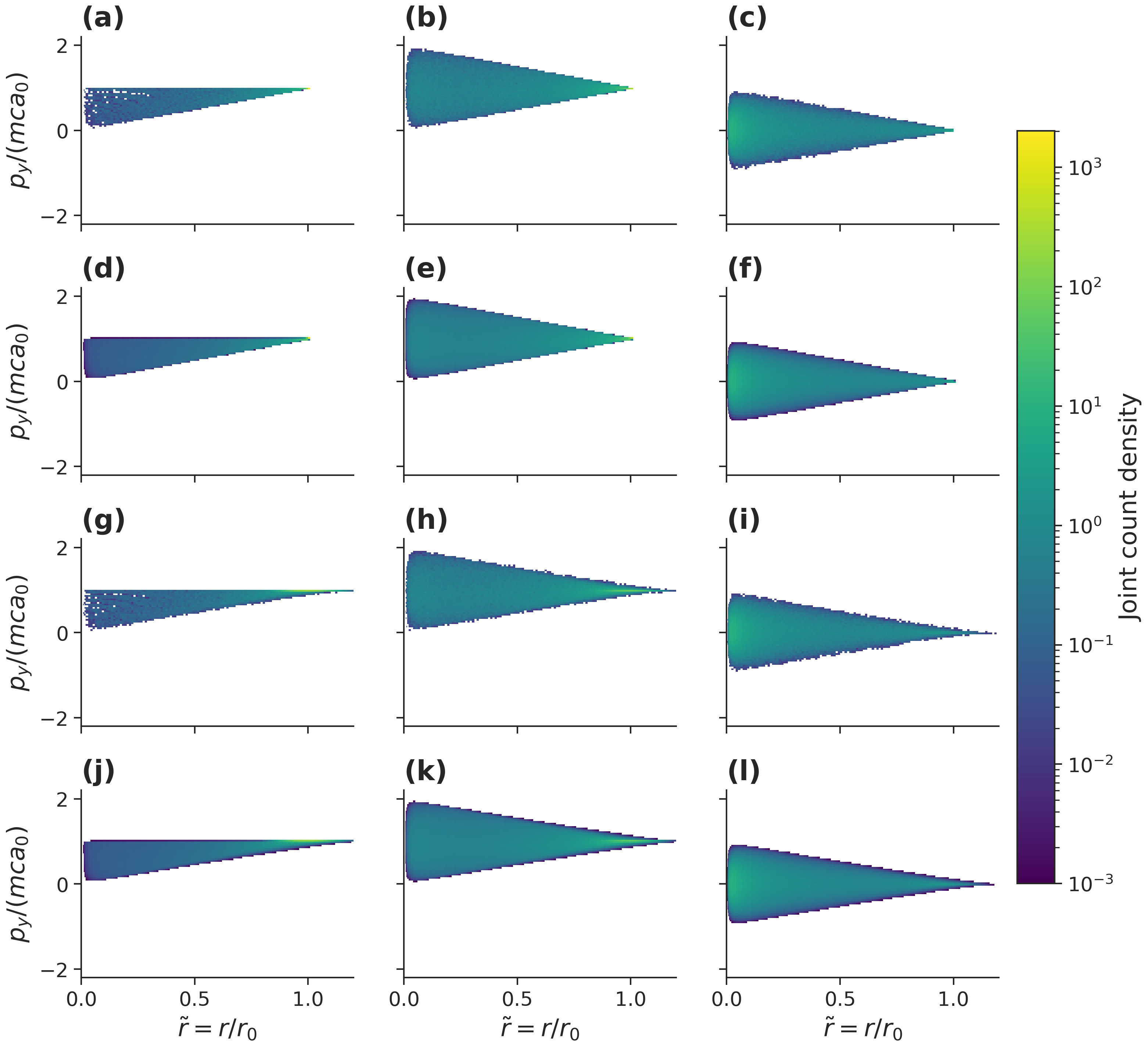}
\caption{Full joint count-density sequence for the monochromatic plane wave. Rows show the cold beam in EPOCH3D and the kinetic solver, then the Gaussian incoming count law in EPOCH3D and the kinetic solver. Columns correspond to $\phi=\pi/2$, $4.5\pi$ and $16\pi$. Coordinates, normalisation and survival-bin treatment are those of Fig.~\ref{fig:joint_plane_wave_comparison}. The logarithmic colour scale is common to all panels of this sequence. The early one-sided structure develops into a broader transverse distribution correlated with longitudinal cooling.}
\label{fig:app_joint_monochromatic}
\end{figure}

\begin{figure}[htbp]
\centering
\includegraphics[width=\linewidth]{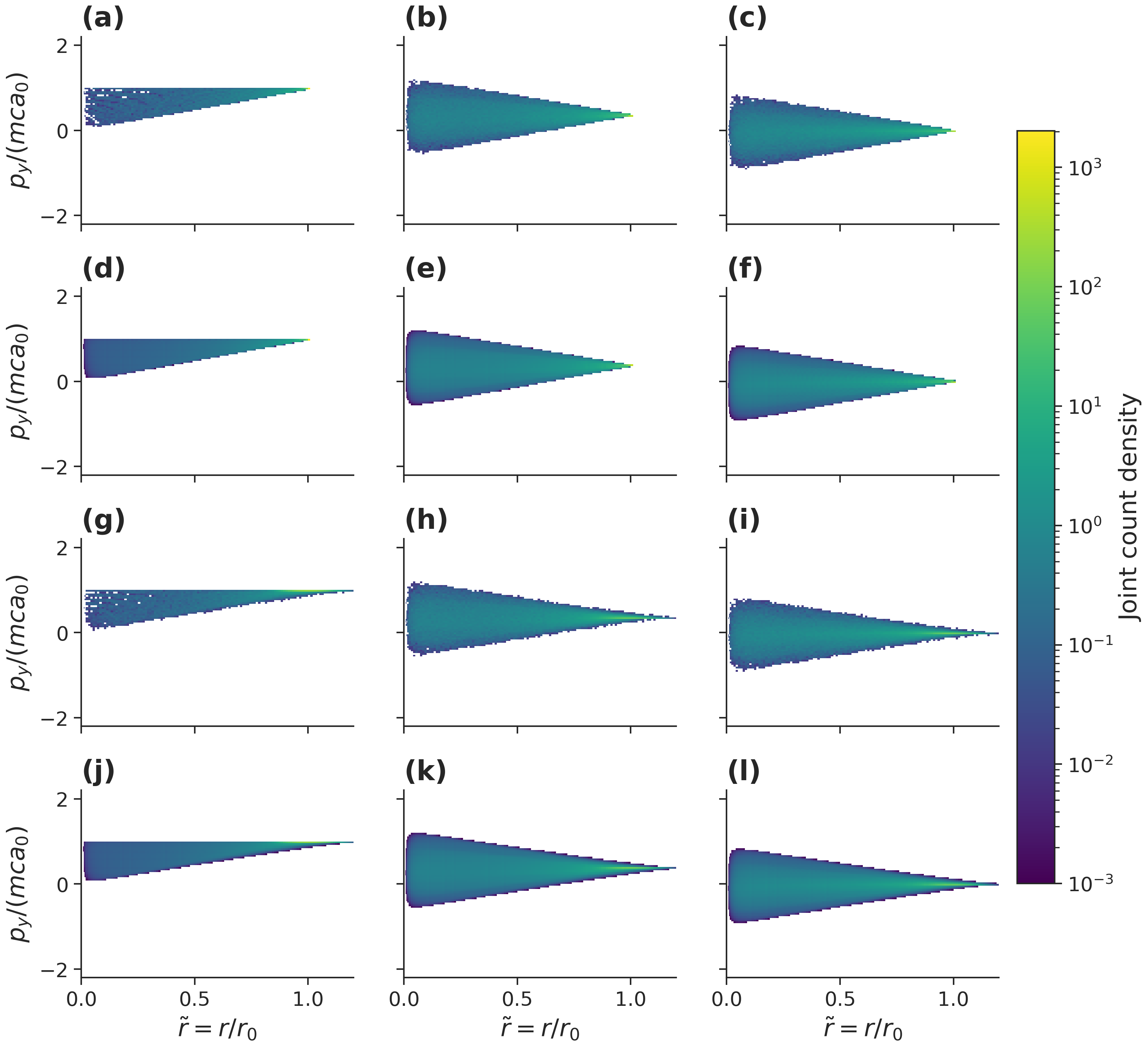}
\caption{The same full joint count-density comparison as Fig.~\ref{fig:app_joint_monochromatic}, for the trailing Gaussian vector-potential envelope. The row and column arrangements are identical. The logarithmic colour scale is common within this sequence; the selected two-wave comparison in Fig.~\ref{fig:joint_plane_wave_comparison} uses a single scale across both waveforms.}
\label{fig:app_joint_gaussian}
\end{figure}

\clearpage
\section{Non-existence of a Nontrivial Collisional Equilibrium $\mathcal{C}[f_0] = 0$}
\label{app:non_trivial}

In classical kinetic theory, hydrodynamic closures are commonly derived via a Chapman--Enskog expansion around a nontrivial local equilibrium distribution $f_0$ satisfying $\mathcal{C}[f_0] = 0$. Here we show that the QED photon-emission operator $\mathcal{C}[f]$ in Eqs.~\eqref{eq:covariant_vlasov} and \eqref{eq:C_gain_loss} admits no nontrivial non-negative equilibrium solution on $r = k\cdot p > 0$ whenever the local electromagnetic field is non-vanishing ($|a'(\phi)| > 0$).

Consider a spacetime point where $|a'(\phi)| > 0$, so that $\chi(\phi, r) = r|a'(\phi)|/m^2 > 0$ for all $r > 0$, and the differential emission rate $W_{\phi}(\phi, r, \eta)$ in Eq.~\eqref{eq:W_phi_rate} is strictly positive for all $\eta \in (0, 1)$. For any smooth, bounded observable $\Psi(r)$ depending only on $r = k\cdot p$, integrating Eq.~\eqref{eq:C_gain_loss} against $\Psi(k\cdot p)$ over the invariant momentum measure $dP = d^3p/p^0 = dr\,d^2p_{\perp}/r$ and applying the duality relation of Eqs.~\eqref{eq:dual_1d}--\eqref{eq:generator_1d} gives
\begin{equation}
\int dP\,\Psi(k\cdot p)\,\mathcal{C}[f](x,p)
= \int_0^{\infty} dr\,\tilde{f}(x,r)\,\mathcal{L}_{\phi}\Psi(r),
\label{D1}
\end{equation}
where $\tilde{f}(x,r) \equiv \int d^2p_{\perp}\,f(x,r,p_{\perp}) \ge 0$ is the transverse-integrated density and
\begin{equation}
\mathcal{L}_{\phi}\Psi(r) = \int_0^1 d\eta\,W_{\phi}(\phi,r,\eta)\bigl[\Psi((1-\eta)r) - \Psi(r)\bigr].
\label{D2}
\end{equation}

Introduce the inverse light-front momentum $u \equiv 1/r \in (0, \infty)$. Under a single photon emission carrying momentum fraction $\eta \in (0, 1)$, the electron light-front momentum decreases to $(1-\eta)r$, which shifts $u$ strictly upward:
\begin{equation}
u \longmapsto \frac{u}{1-\eta} = u + y, \qquad y \equiv \frac{\eta}{1-\eta}u > 0.
\label{D3}
\end{equation}
Defining the induced density $\hat{f}(x,u) \equiv u^{-2}\tilde{f}(x, 1/u) \ge 0$ (so that $\tilde{f}(x,r)\,dr = \hat{f}(x,u)\,du$) and the transformed emission kernel $\tilde{w}(y, 1/u)\,dy \equiv W_{\phi}(\phi, 1/u, \eta)\,d\eta$, Eq.~\eqref{D1} takes the form
\begin{equation}
\int dP\,\psi\!\left(\frac{1}{k\cdot p}\right)\mathcal{C}[f](x,p)
= \int_0^{\infty} du\,\hat{f}(x,u)\,\mathcal{L}[\psi](u),
\label{D4}
\end{equation}
for $\psi(u) \equiv \Psi(1/u)$, where
\begin{equation}
\mathcal{L}[\psi](u) = \int_0^{\infty} dy\,\tilde{w}\!\left(y, \frac{1}{u}\right)\bigl[\psi(u+y) - \psi(u)\bigr].
\label{D5}
\end{equation}
Because $\eta = y/(u+y) \in (0,1)$ maps bijectively onto $y \in (0, \infty)$ with $d\eta/dy = u/(u+y)^2 > 0$, we have $\tilde{w}(y, 1/u) > 0$ for all $u > 0$ and $y > 0$.

Now choose the bounded, smooth test function $\psi(u) = 1 - e^{-u}$ on $u \in (0, \infty)$. For every $u > 0$ and $y > 0$,
\begin{equation}
\psi(u+y) - \psi(u) = e^{-u}\bigl(1 - e^{-y}\bigr) > 0,
\label{D6}
\end{equation}
so that
\begin{equation}
\mathcal{L}[\psi](u) = e^{-u}\int_0^{\infty} dy\,\tilde{w}\!\left(y, \frac{1}{u}\right)\bigl(1 - e^{-y}\bigr) > 0
\qquad \forall\, u > 0,
\label{D7}
\end{equation}
where the integral converges at $y \to 0$ (since $\tilde{w}(1-e^{-y}) \propto y^{-2/3} y = y^{1/3}$) and decays exponentially as $y \to \infty$.

Suppose toward a contradiction that there exists a nontrivial physical equilibrium distribution $f_0(p) \ge 0$ supported on $r = k\cdot p > 0$ (i.e., $\int_{r>0} dP\,(k\cdot p)f_0(p) = \int_0^{\infty} du\,\hat{f}_0(u) > 0$) satisfying $\mathcal{C}[f_0] = 0$. Evaluating Eq.~\eqref{D4} on $f = f_0$ with $\psi(u) = 1 - e^{-u}$ yields
\begin{equation}
0 = \int_0^{\infty} du\,\hat{f}_0(u)\,\mathcal{L}[\psi](u).
\label{D8}
\end{equation}
However, since $\hat{f}_0(u) \ge 0$ is not identically zero on $(0, \infty)$ and $\mathcal{L}[\psi](u) > 0$ strictly for all $u > 0$, the right-hand side of Eq.~\eqref{D8} is strictly positive, yielding a contradiction. Thus, no nontrivial collisional equilibrium $f_0 \ge 0$ exists on $r > 0$ (the only stationary states are the trivial vacuum $f_0 \equiv 0$ or the unphysical zero-energy boundary singularity concentrated at $r = 0$, where $\chi = 0$ and emission ceases).

\clearpage
\bibliographystyle{apsrev4-2}
\bibliography{bibliography}

\end{document}